\documentclass[a4paper,UKenglish,cleveref]{lipics-v2021}
\usepackage{enumitem}
\usepackage{tikz}

\usepackage{thmtools} 
\theoremstyle{plain}

\newcounter{rstsavedthm}
\newcommand{\restatestmt}[2]{%
  \setcounter{rstsavedthm}{\value{theorem}}%
  \begingroup
  \renewcommand{\thetheorem}{\ref*{#2}}%
  \renewcommand{\theHtheorem}{restated.#2}%
  \csname #1\endcsname*%
  \endgroup
  \setcounter{theorem}{\value{rstsavedthm}}%
}

\theoremstyle{claimstyle}
\newtheorem{ownclaim}{Claim}
\theoremstyle{remark}
\newtheorem{ownremark}{Remark}
\theoremstyle{plain}
\crefname{ownclaim}{Claim}{Claims}\Crefname{ownclaim}{Claim}{Claims}
\crefname{ownremark}{Remark}{Remarks}\Crefname{ownremark}{Remark}{Remarks}
\AtBeginDocument{%
  
  }

\title{Edge-Disjoint Stable Matchings in the Stable Roommates Problem: A Complexity Dichotomy}
\titlerunning{Edge-Disjoint Stable Matchings in the Stable Roommates Problem}
\author{Dhanyamol Antony}{School of Data Science, Indian Institute of Science Education and Research Thiruvananthapuram, India}{dhanyamolantony@iisertvm.ac.in}{}{}
\author{Amber Rajesh Borse}{School of Data Science, Indian Institute of Science Education and Research Thiruvananthapuram, India}{amberborse21@iisertvm.ac.in}{}{}
\authorrunning{D. Antony and A. R. Borse}
\Copyright{Dhanyamol Antony and Amber Rajesh Borse}

\usepackage{algorithm}
\usepackage{algpseudocode}

\newcommand{\MDS}[1]{\textup{\textsc{Disjoint-#1}}}
\newcommand{\COL}[1]{\textup{$#1$-\textsc{Colouring}}}
\newcommand{\Ag}{\mathcal{A}}
\newcommand{\OPT}{\mathrm{OPT}}
\newcommand{\mm}[2]{m_{#1,#2}}
\newcommand{\ww}[2]{w_{#1,#2}}
\newcommand{\blk}{\bot}
\newcommand{\tw}{\mathrm{tw}}
\newcommand{\SP}{\mathrm{SP}}
\newcommand{\pos}{\mathrm{pos}}

\EventEditors{John Q. Open and Joan R. Access}
\EventNoEds{2}
\EventLongTitle{ }
\EventShortTitle{}
\EventAcronym{}
\EventYear{}
\EventDate{}
\EventLocation{}
\EventLogo{}
\SeriesVolume{42}
\ArticleNo{23}

\hideLIPIcs 
\nolinenumbers 

\begin{document}

\maketitle

\begin{abstract}
In the Stable Roommates problem, every agent ranks a subset of the other agents,
and a matching is stable if no two agents prefer each other to their assigned
partners. We study the problem of deciding whether a given instance of the Stable
Roommates problem admits $c$ stable matchings that are pairwise edge-disjoint,
that is, no two agents are partners in more than one of them. For the bipartite version of the problem, namely the Stable Marriage problem, Ganesh et al.\
(WG~2021) showed that the maximum number of pairwise edge-disjoint stable
matchings can be found in linear time, and asked whether the corresponding
problem for Stable Roommates instances is tractable.

We show that the problem is hard already for two matchings: for every fixed
$c\ge2$, it is NP-complete to decide whether a Stable Roommates instance admits
$c$ pairwise edge-disjoint stable matchings, for both incomplete and complete
preference lists. This is tight, since a single stable matching can be found in
polynomial time by Irving's algorithm. The proof is a reduction from
$2c$-\textsc{Colouring} based on a gadget that is connected to its neighbours
through two agents; for $c=2$, the analogous gadget with only one such agent
does not suffice. The hardness persists with ties under both strong and super-stability, and for
incomplete preference lists even when all preference lists have bounded length.
Moreover, unless $\mathrm{P}=\mathrm{NP}$, the maximum number of
pairwise edge-disjoint stable matchings cannot be approximated within a factor
smaller than $3$, and, as an immediate consequence of the hardness for $c=2$,
the problem is not in XP parameterised by $c$.

On the positive side, whenever some pair of agents is mutually acceptable, at most
$\min\{\Delta,\tw\}$ pairwise edge-disjoint stable matchings can exist, where $\Delta$ is the maximum preference  list length and $\tw$ the
treewidth of the acceptability graph  whose
vertices are the agents and edges are the mutually acceptable pairs, so a single stable matching is a
$\max\{1,\min\{\Delta,\tw\}\}$-approximation. A dynamic program over tree
decompositions shows that the problem is fixed-parameter tractable in $\tw+\Delta$,
and more generally in $\tw$ plus the maximum number of stable partners of an agent,
and that it is in XP parameterised by $\tw$ alone, even when $c$ is part of the
input.
\end{abstract}

\newpage

\section{Introduction}\label{sec:intro}

The Stable Roommates problem (SR) is the non-bipartite counterpart of the
Stable Marriage problem introduced by Gale and Shapley~\cite{GaleShapley62}.
In the Stable Marriage problem (SM), the agents are divided into two disjoint sets, and only agents from different sets can be matched, whereas in
Stable Roommates problem any pair of agents can be matched.  Each agent ranks the agents it finds acceptable, and a matching is
\emph{stable} if no two agents prefer each other to their partners. Unlike in
Stable Marriage problem, a stable matching need not exist in Stable Roommates problem, but Irving~\cite{Irving85}
showed how to find one, or to decide that none exists, in polynomial time.

Sometimes one stable matching is not enough. Suppose roommates, lab partners or
sparring partners are to be assigned over several rounds: every round should be
stable, but nobody should be paired with the same person twice. More generally, one
may want several different stable solutions to choose from. This leads to the
following problem.

\begin{quote}
\textsc{Disjoint Stable Roommates}: given an SR instance and an integer $c$, do there exist
$c$ stable matchings that are pairwise edge-disjoint, that is,
such that no pair of agents belongs to two of them?
\end{quote}

For Stable Marriage problem, Ganesh, Vishwa, Nimbhorkar, and
Philip~\cite{GaneshEtAl21} showed that the maximum number of pairwise
edge-disjoint stable matchings can be found in linear time by exploiting the
distributive lattice structure of stable matchings. Stable Roommates problem has no analogous distributive lattice structure, and their
algorithm does not carry over. In fact, they ask whether the maximum number of pairwise
edge-disjoint stable matchings can also be found in polynomial time for the
Stable Roommates problem.

In an updated version of their paper, posted on arXiv in October 2026, Ganesh et
al.~\cite{GaneshEtAl26} prove that it is NP-complete to decide whether an SR
instance admits three pairwise edge-disjoint stable matchings or at most two, by
a reduction from \COL{3}. Their result and ours were obtained independently.
Their reduction does not settle the case of two matchings, since every instance
it constructs admits two edge-disjoint stable matchings. We show that the
problem is NP-complete already for two matchings, and in fact for every fixed
number $c\ge2$ of matchings.

We consider the two variants: in \emph{Stable Roommates with Incomplete
lists} (SRI), agents may find some other agents unacceptable, while in
\emph{Stable Roommates with complete lists} (SRP), every agent finds every other
agent acceptable. Our main result is the following.

\begin{restatable}{theorem}{main}\label{thm:main}
For every fixed integer $c\ge2$, it is NP-complete to decide whether an SRI
instance, or an SRP instance, admits $c$ pairwise edge-disjoint stable
matchings. If $c$ is part of the input, the problem is NP-complete for both SRI
and SRP.
\end{restatable}

For $c=1$, the problem asks for a single stable matching and is solvable in
polynomial time by Irving's algorithm~\cite{Irving85}. Together with
\Cref{thm:main}, this determines the complexity of the problem for every fixed
$c$.

\subparagraph*{The reduction.}
We reduce from \COL{2c}: given a graph $G$, decide whether
there is a map
$\chi\colon V(G)\to\{1,\ldots,2c\}$ such that
$\chi(u)\ne\chi(v)$ for every edge $uv\in E(G)$. In the reduction, each vertex of $G$ is replaced by a copy of a small gadget
that, on its own, is a Stable Marriage instance with exactly $k=c+1$ stable
configurations, which we call \emph{states}. The states correspond to pairwise edge-disjoint perfect
matchings of the gadget. Two agents in each gadget, called its \emph{ports},
also rank the corresponding ports of neighbouring gadgets. Their preference
lists are arranged so that each port prefers its neighbouring ports to its
internal partner in exactly one state; we call the port \emph{hungry} in that
state. The two ports are hungry in two different states, which we designate as
states $0$ and $c$. An edge between
the ports of two adjacent gadgets therefore blocks a matching exactly when both
gadgets are in the same hungry state. As a result, the stable matchings of the
constructed instance $I_{c+1}(G)$ correspond to the state assignments in which the
vertices in state $0$ form an independent set, and so do the vertices in state $c$.

The edge-disjointness is ensured as follows: two stable
matchings are edge-disjoint if and only if they assign different states to
every vertex. Hence $c$ pairwise edge-disjoint stable matchings
$M_1,\ldots,M_c$ omit exactly one of the $c+1$ states at each vertex, so
every vertex is in a hungry state, $0$ or $c$, in some $M_r$. The key idea is
to read off a colour from this: $r$ if $v$ is in state $0$ in $M_r$, and
otherwise $c+r$ if $v$ is in state $c$ in $M_r$. Vertices of the same colour
are in the same hungry state of the same matching, so they are non-adjacent.
Reversing this encoding turns a proper $2c$-colouring into $c$ such matchings
(\Cref{sec:hardness}). Therefore, for every graph $G$ with at least one vertex,
\[
G\text{ is }2c\text{-colourable}
\quad\Longleftrightarrow\quad
I_{c+1}(G)\text{ admits }c\text{ pairwise edge-disjoint stable matchings}.
\]
The same construction works uniformly for every $c\ge2$: for $c=2$ it has three states and
encodes \COL{4}, and in general it has $c+1$ states and encodes
\COL{2c}. \Cref{fig:coupled} in \Cref{sec:hardness} shows the constructed
instance for $c=2$ when $G$ is a triangle.

\subparagraph*{Why two ports are needed.}
A simpler idea is to connect neighbouring gadgets through a single port. With
$c$ states, such a gadget encodes \COL{c}, which is NP-complete for
$c\ge3$; for $c=3$, this is essentially the reduction obtained
independently by Ganesh et al.~\cite{GaneshEtAl26}. For $c=2$, however, the
one-port construction only tests whether $G$ is bipartite, which can be decided
in polynomial time, and with more than two states it always yields a
yes-instance (Appendix~\ref{app:variant}). The second
port, which is hungry in a different state, overcomes this obstacle: with three
states and two ports, two edge-disjoint stable matchings encode four colours
instead of two. This is what makes the case $c=2$ hard, and it also yields the
inapproximability factor of $3$ below; in the instances
of~\cite{GaneshEtAl26}, the optimum is always $2$ or $3$, which rules out only
factors smaller than $3/2$.

Stable Roommates with complete lists need some care, since completing the lists could create new stable
matchings. In our construction, however, no stable matching uses any of the
added pairs. Thus, completing the lists does not create new stable matchings,
and the result carries over from SRI to SRP.

\textbf{Further results.}
The construction has several other consequences. For
SRI, the hardness persists even when every preference list has length at most
$3c+\lceil\sqrt{2c}\rceil$. Since strict preferences are a special case of
preferences with ties, the hardness also holds under weak, strong, and
super-stability. Finally, combining the construction for $c=2$ with the
hardness of $4$-colouring $3$-colourable graphs~\cite{KhannaLinialSafra00}, we
show that, unless $\mathrm{P}=\mathrm{NP}$, the maximum number of pairwise
edge-disjoint stable matchings cannot be approximated within any factor
strictly smaller than $3$, even on instances known to admit a stable matching.

For the algorithmic part, let $\Delta$ be the maximum length of a preference list,
let $\tw$ denote the treewidth of the \emph{acceptability graph}, whose
vertices are the agents and edges are the mutually acceptable pairs,
and let $s$ be the maximum number of stable partners of an agent. We show that,
whenever some pair is acceptable, at most $\min\{\Delta,\tw\}$ pairwise
edge-disjoint stable matchings can exist,
and give a dynamic program that, given a tree decomposition of width $w$,
decides whether there are $c$ pairwise edge-disjoint stable matchings in time
  $(\Delta+1)^{c(w+1)}\,(w+c)^{O(1)}\,n.$ If we restrict every agent's preference list to its stable partners, then $\Delta$ can be replaced by the number of stable partners $s$. Whether the problem is fixed-parameter tractable when parameterised by $\tw$ alone remains open. 

\textbf{Related work.}
With ties, several notions of stability are considered. A pair $\{x,y\}$ not
in a matching $M$ blocks $M$ \emph{weakly} if both $x$ and $y$ strictly prefer
each other to their partners; it blocks $M$ \emph{strongly} if one agent
strictly prefers the other to its partner and the other is at least
indifferent; and it blocks $M$ \emph{in the super sense} if both agents are
at least indifferent. A matching is \emph{weakly stable}, \emph{strongly
stable}, or \emph{super-stable} if it has no blocking pair of the corresponding
type. Ronn~\cite{Ronn90} showed that deciding whether an SR instance with ties
and complete lists admits a weakly stable matching is NP-complete. Irving and
Manlove~\cite{IrvingManlove02} studied super-stability and weak stability in
Stable Roommates with ties, while Scott~\cite{Scott05} gave an
$O(m^2)$-time algorithm for finding a strongly stable matching, or reporting
that none exists; Kunysz~\cite{Kunysz16} later improved the running time to
$O(nm)$. Fleiner, Irving and Manlove~\cite{FleinerIrvingManlove07} gave
efficient algorithms for super-stability with partially ordered preference
lists and forbidden pairs. Cseh and Manlove~\cite{CsehManlove16} studied
Stable Roommates with forced and forbidden edges and showed that several such
variants are NP-hard, and Cseh, Irving and Manlove~\cite{CsehIrvingManlove19}
studied the complexity of Stable Roommates with short preference lists. The
structure of the set of all stable matchings in Stable Roommates, including the
computation of all stable pairs, was described by Gusfield~\cite{Gusfield88}.
Diverse families of stable matchings in Stable Marriage
were studied by Ganesh et al.~\cite{GaneshEtAl21} and de Berg,
López Martínez, and Spieksma~\cite{deBergEtAl25}, both exploiting the lattice
structure, while Fomin et al.~\cite{FominEtAl20} studied diverse pairs of
matchings without stability constraints. Karlin, Oveis Gharan, and Weber~\cite{KarlinOveisGharanWeber18}
proved a simply exponential upper bound on the number of stable matchings in
Stable Marriage. Their result concerns the
total number of stable matchings in an instance, whereas we study the
computational complexity of determining the maximum number of pairwise
edge-disjoint stable matchings, in particular, of deciding whether an instance
admits $c$ of them. Thus, the two results address different aspects of the structure
of stable matchings.

Tan~\cite{Tan90} studied \emph{maximum stable matchings} in Stable Roommates:
a largest set of disjoint pairs that is stable among the agents it covers,
which exists even when the whole instance admits no stable matching, and gave
an $O(n^2)$-time algorithm to find one. This notion is weaker than ordinary
stability; note that, in the ordinary sense, all stable matchings of an
instance have the same cardinality (\Cref{prop:rural}). In our setting, every
matching in the family is required to be stable in the ordinary sense, and the
difficulty comes from requiring several such matchings to be pairwise
edge-disjoint.

Without preferences, and in contrast to the bipartite case, deciding whether a
graph has two edge-disjoint perfect matchings is NP-hard already for cubic
graphs~\cite{Holyer81,FominEtAl20}, as noted by Ganesh et
al.~\cite{GaneshEtAl21}. Our result does not follow from this: with strict
preferences, stability severely restricts which matchings are admissible (a
single stable matching can be found in polynomial time), and we show that
hardness persists under this restriction.

The hardness results discussed above involve additional features such as ties
or edge restrictions. Our hardness result uses neither: every matching in the
family is stable in the ordinary sense, and the difficulty comes solely from
requiring several stable matchings to be pairwise edge-disjoint.
\Cref{thm:main} shows that this requirement alone makes the problem
NP-complete, already for two matchings.

Proofs of statements marked with~$\star$ are deferred to the appendix.

\section{Preliminaries}\label{sec:prelim}

\textbf{General notation.}
For a positive integer $c$, let $[c]=\{1,\dots,c\}$. All graphs
considered in this paper are finite, simple, and undirected. For a graph
$G=(V,E)$ and a vertex $v\in V$, $N_G(v)$ denotes the set of neighbours
of $v$, $\deg_G(v)=|N_G(v)|$ denotes its degree, and $\Delta(G)$ denotes the maximum
degree of $G$; we omit the subscript $G$ when the graph is clear. For
$X\subseteq V$, the \emph{induced subgraph} $G[X]$ has vertex set $X$ and
contains all edges of $G$ with both endpoints in $X$, and $G-v$ denotes
$G[V\setminus\{v\}]$. A set $X\subseteq V$ is \emph{independent} if no edge
of $G$ has both endpoints in $X$. 

\textbf{Stable Roommates.}
A \emph{Stable Roommates with Incomplete lists (SRI) instance} $I$ consists
of a finite set $\Ag$ of agents and, for each $x\in\Ag$, a strict total order,
called the \emph{original list} of $x$, on a set
$O(x)\subseteq\Ag\setminus\{x\}$ of agents that $x$ finds \emph{acceptable},
such that $y\in O(x)$ if and only if $x\in O(y)$. A \emph{Stable Roommates
with complete lists (SRP) instance} is an SRI instance in which
$O(x)=\Ag\setminus\{x\}$ for every $x$.
We write $y\succ_x z$ if $x$ prefers $y$ to $z$. A pair $\{x,y\}$ with
$y\in O(x)$ is an \emph{acceptable pair}. A \emph{matching} $M$ is a set of
pairwise disjoint acceptable pairs; $M(x)$ denotes the partner of $x$, and
$M(x)=\bot$ if $x$ is unmatched, where every agent prefers each acceptable
agent to $\bot$. An agent is \emph{matched} in $M$ if $M(x)\neq\bot$. A pair
$\{x,y\}\notin M$ \emph{blocks} $M$ if $y\succ_x M(x)$ and
$x\succ_y M(y)$; $M$ is \emph{stable} if no acceptable pair blocks it. Two
matchings are \emph{edge-disjoint} if they have no pair in common.

For the SRP instance used in the reductions, we fix an arbitrary total order
$<_{\Ag}$ on $\Ag$ and append to each original list the \emph{tail}
$T(x)=\Ag\setminus(O(x)\cup\{x\})$, ordered according to $<_{\Ag}$. A pair
$\{x,y\}$ with $y\in T(x)$ is a \emph{tail pair}, and the resulting SRP
instance is called the \emph{completion} of the SRI instance. Given a matching
$M$ of either instance, an agent $x$ is \emph{low} if $M(x)\notin O(x)$, that
is, if $x$ is unmatched or matched to a tail agent. A low agent prefers every
agent of $O(x)$ to its partner.  
All our proofs use only this property of low agents, so they apply verbatim to
the SRI and SRP instances, for every choice of $<_{\Ag}$.

\begin{lemma}\label{lem:first}
Let $M$ be a stable matching of the SRI or SRP instance under consideration, and let $x$ be the
first agent on the original list of some agent $y$. Then $x$ is not low in $M$.
\end{lemma}

\begin{proof}
Assume that $x$ is low. Since $y\in O(x)$, agent $x$ prefers $y$ to $M(x)$.
Moreover, $M(x)\notin O(x)$ implies $M(y)\neq x$. Since $x$ is the first agent
on the original list of $y$, agent $y$ prefers $x$ to $M(y)$. Thus $\{x,y\}$
blocks $M$, a contradiction.
\end{proof}

Let $n=|\Ag|$ be the number of agents and $\Delta(I)=\max_{x\in\Ag}|O(x)|$ be 
the maximum length of a preference list. The \emph{acceptability graph} of $I$ is the
graph $G_I$ with vertex set $\Ag$ whose edges are the acceptable pairs; thus
$\Delta(I)=\Delta(G_I)$, and a matching of $I$ is a matching of the graph $G_I$.
A \emph{stable pair} of $I$ is an acceptable pair that belongs to at least one stable matching of $I$. For an agent $x$, let $\SP(x)$ denote the set of \emph{stable partners} of $x$, consisting of all agents $y$ such that $\{x,y\}$ is a stable pair. Let $s(I)=\max_{x\in\Ag}|\SP(x)|$. Since every stable partner of an agent is necessarily an acceptable partner, we have $\SP(x)\subseteq O(x)$ for every $x\in\Ag$, and hence $s(I)\leq\Delta(I)$. We use the following
classical fact, the roommates analogue of the Rural Hospitals Theorem.

\begin{restatable}[{\cite[Chapter~4]{GusfieldIrving89}}; $\star$]{proposition}{rstproprural}\label{prop:rural}
All stable matchings of an SRI instance match the same set of agents.
\end{restatable}

For an instance $I$ admitting a stable matching, we call this common set of agents
the \emph{matched set} of $I$ and denote it by $S(I)$.

\textbf{The problems.}
For a fixed integer $c\ge 1$, the problem $c$-\MDS{SRI} (respectively
$c$-\MDS{SRP}) asks whether a given SRI (respectively SRP) instance admits
$c$ distinct, pairwise edge-disjoint stable matchings; in \MDS{SRI} and
\MDS{SRP}, the integer $c$ is part of the input. Throughout, a \emph{family}
of matchings is a set, so its members are distinct, and ``$c$ pairwise
edge-disjoint stable matchings'' always means $c$ distinct ones. Distinctness
matters only for instances without acceptable pairs, whose only matching is
the empty one: as soon as some pair is acceptable, every stable matching is
non-empty, and non-empty edge-disjoint matchings are automatically distinct.
For an instance $I$ that admits a stable
matching, $\OPT(I)$ denotes the maximum number of pairwise edge-disjoint
stable matchings of $I$. Thus
$\OPT(I)\ge1$.

\begin{restatable}[$\star$]{lemma}{rstlemnp}\label{lem:np}
\MDS{SRI} and \MDS{SRP}, as well as $c$-\MDS{SRI} and $c$-\MDS{SRP}, are in NP.
\end{restatable}

\textbf{Complexity notions.}
A \emph{parameterised problem} is a decision problem in which each instance $I$
has a non-negative integer \emph{parameter} $p(I)$. It is
\emph{fixed-parameter tractable} (FPT) if it can be solved in time
$f(p(I))\cdot|I|^{O(1)}$, and it is in \emph{XP} if it can be solved in time
$|I|^{f(p(I))}$, for some computable function $f$. Every FPT problem is in XP,
and a parameterised problem that is NP-hard for some fixed value of the
parameter is not in XP unless $\mathrm{P}=\mathrm{NP}$. A W[1]-hard problem is
not FPT unless $\mathrm{FPT}=\mathrm{W[1]}$. We refer to~\cite{CyganEtAl15} for
exposition of this topic.

\textbf{Treewidth.}
A \emph{tree decomposition} of a graph $G=(V,E)$ is a pair
$(T,\{X_t\}_{t\in V(T)})$, where $T$ is a tree whose nodes are indexed by
the bags $X_t\subseteq V$, such that (i) every vertex of $G$ lies in some bag,
(ii) for every edge $\{u,v\}\in E$, some bag contains both $u$ and $v$, and
(iii) for every vertex $v$, the set of nodes $t$ with $v\in X_t$ induces a
connected subtree of $T$. Its \emph{width} is
$\max_t|X_t|-1$, and the \emph{treewidth} $\tw(G)$ of $G$ is the minimum
width of a tree decomposition of $G$. For an SRI instance $I$, let
$\tw(I)=\tw(G_I)$, or simply $\tw$ when the instance is clear. Treewidth does
not increase when vertices or edges are deleted, since a tree decomposition of
$G$ restricts to one of every subgraph.

\begin{restatable}[Folklore; $\star$]{lemma}{rstlemdegtw}\label{lem:degtw}
Every graph $G=(V,E)$ with $V\neq\emptyset$ has a vertex of degree at most
$\tw(G)$. Consequently, if every vertex of $G$ has degree at least $d$, then
$\tw(G)\ge d$; moreover, $|E|\le\tw(G)\cdot|V|$.
\end{restatable}

\textbf{Graph colouring.}
For $q\in\mathbb{N}$, a \emph{proper $q$-colouring} of a graph $G=(V,E)$ is a
map $\chi:V\to[q]$ with $\chi(u)\neq\chi(v)$ for every edge $\{u,v\}\in E$;
its \emph{colour classes} $\chi^{-1}(i)$ are independent sets. The problem
\COL{q} asks whether a given graph has a proper $q$-colouring. \COL{3} is
NP-complete~\cite{GJS76}. For fixed $q>3$, adding $q-3$ new vertices
that are adjacent to each other and to all vertices of $G$ gives a graph
that is $q$-colourable if and only if $G$ is
$3$-colourable. Hence, for every fixed $q\ge3$, \COL{q}
is NP-complete.
Moreover, Emden-Weinert, Hougardy and Kreuter~\cite{EWHK98} proved that
\COL{q} is NP-complete on graphs of maximum degree at most $D$ whenever
$3\le q\le D-k_D-1$, where $k_D$ is the largest integer with
$(k_D+1)(k_D+2)\le D$; this is the formulation used by Molloy and
Reed~\cite{MolloyReed14}. For $q\ge3$, let
$\delta_q:=q-1+\lceil\sqrt{q}\,\rceil$ and $s=\lceil\sqrt{q}\,\rceil$. Since
$s^2\ge q$, we have $s(s+1)>q-1+s=\delta_q$, so $k_{\delta_q}\le s-2$ and hence
$\delta_q-k_{\delta_q}-1\ge q$. Consequently, for every fixed $q\ge3$, \COL{q}
remains NP-complete on graphs of maximum degree at most $\delta_q$.

\section{The two-port Latin-square gadget}\label{sec:gadget}

This section describes the gadget used in our reduction from
\COL{2c}. The gadget has $k$ stable states, where we will
later set $k=c+1$. Its two ports are designed so that each port is
\emph{hungry} in a prescribed state. Combining copies of the gadget according
to the edges of the input graph will enforce the colouring constraints.

\subsection{Construction}
\label{subsec:construction}
Throughout this section, fix an integer $k\ge3$ and a graph $G=(V,E)$.
All indices of agents inside a gadget are taken modulo $k$; for instance,
$\ww{v}{k}=\ww{v}{0}$ and $\mm{v}{-1}=\mm{v}{k-1}$.

For every vertex $v\in V$ we introduce $2k$ agents; the
\emph{men} $\mm{v}{0},\dots,\mm{v}{k-1}$ and the \emph{women}
$\ww{v}{0},\dots,\ww{v}{k-1}$, with the original lists as follows:
\[
\begin{array}{r@{\ }l@{\qquad}l}
\mm{v}{i}: & \ww{v}{i}\succ\ww{v}{i+1}\succ\cdots\succ\ww{v}{i+k-1}
           & (1\le i\le k-1),\\[3pt]
\mm{v}{0}: & \ww{v}{0}\succ\cdots\succ\ww{v}{k-2}\succ
             \bigl[\,\mm{u}{0}:u\in N_G(v)\,\bigr]\succ\ww{v}{k-1}, & \\[3pt]
\ww{v}{j}: & \mm{v}{j+1}\succ\mm{v}{j+2}\succ\cdots\succ\mm{v}{j+k-1}\succ\mm{v}{j}
           & (1\le j\le k-1),\\[3pt]
\ww{v}{0}: & \mm{v}{1}\succ\cdots\succ\mm{v}{k-1}\succ
             \bigl[\,\ww{u}{0}:u\in N_G(v)\,\bigr]\succ\mm{v}{0}, &
\end{array}
\]
where the bracketed sets of agents are called \emph{neighbour blocks}, and the
agents within each neighbour block are listed in an arbitrary order. The $2k$ agents
introduced for $v$ form the \emph{gadget} of $v$; we call them the \emph{gadget
agents} of $v$. For brevity, the neighbour block of $\mm{v}{0}$ is called its
\emph{$m$-block} and the neighbour block of $\ww{v}{0}$ its \emph{$w$-block}; the
two terms are used interchangeably with ``neighbour block'' below.

\emph{Ports:} The agents $\mm{v}{0}$ and $\ww{v}{0}$ are the \emph{ports} of $v$.
They are the only agents whose lists contain agents of other gadgets: $\mm{v}{0}$
also ranks the man-ports $\mm{u}{0}$ of the neighbours $u$ of $v$, and
$\ww{v}{0}$ ranks their woman-ports $\ww{u}{0}$. Every other agent ranks exactly
the $k$ agents of the opposite side in its own gadget. Note that 
the neighbour blocks are placed just above the last gadget agent. Thus $\mm{v}{0}$
prefers a neighbouring port only to $\ww{v}{k-1}$, while $\ww{v}{0}$ prefers a
neighbouring port only to $\mm{v}{0}$. A port can therefore prefer a neighbouring
port to its current gadget partner only when it is matched to this last gadget
choice. This happens in exactly one state: state $k-1$ for $\mm{v}{0}$ and state
$0$ for $\ww{v}{0}$ (see \Cref{def:states,lem:hunger}). The ports of $v$ have
lists of length $k+\deg_G(v)$, and all other lists have length $k$.

\emph{Coupling edges:} For every edge $\{u,v\}\in E$, the pairs
$\{\mm{u}{0},\mm{v}{0}\}$ and $\{\ww{u}{0},\ww{v}{0}\}$ are the
\emph{$m$-coupling edge} and \emph{$w$-coupling edge} of $\{u,v\}$,
respectively. They are the only acceptable pairs between different gadgets.
Each coupling edge joins two agents of the same type, whereas each gadget on
its own is a complete bipartite Stable Marriage instance. By
\Cref{lem:contained}, no stable matching contains a coupling edge; these edges
matter only as potential blocking pairs. If every gadget is in a state, the
$m$-coupling edge of $\{u,v\}$ blocks exactly when $u$ and $v$ are both in
state $k-1$, while the $w$-coupling edge blocks exactly when both are in state
$0$.

\emph{Symmetry and the two instances: }
Acceptability is symmetric: inside a gadget, every man lists every woman and
vice versa, and $\mm{u}{0}$ lies in the neighbour block of $\mm{v}{0}$ if and
only if $u\in N_G(v)$, that is, if and only if $\mm{v}{0}$ lies in the
neighbour block of $\mm{u}{0}$. The same holds for the woman-ports. Let
$I_k(G)$ be the SRI instance with these original lists, and let
$I^{\mathrm{c}}_k(G)$ be its completion as defined in \Cref{sec:prelim}. Both
have the same $2k|V|$ agents and differ only in the tail pairs, which no stable
matching uses (\Cref{lem:contained}).

\emph{The neighbour blocks do not disturb the gadget:}
Removing the neighbour block from the list of $\mm{v}{0}$ leaves
$\ww{v}{0}\succ\cdots\succ\ww{v}{k-1}$, the same cyclic pattern as the generic
man's list with $i=0$. Similarly, removing the neighbour block from the list of
$\ww{v}{0}$ leaves
$\mm{v}{1}\succ\cdots\succ\mm{v}{k-1}\succ\mm{v}{0}$, the same cyclic pattern as
the generic woman's list with $j=0$. Thus, restricted to one gadget, all $2k$
lists follow one cyclic pattern: $\mm{v}{i}$ ranks the women cyclically
starting from $\ww{v}{i}$, while $\ww{v}{j}$ ranks the men cyclically starting
from $\mm{v}{j+1}$ and ending with $\mm{v}{j}$. We may therefore treat the
ports like all other agents when analysing a single gadget
(\Cref{lem:shift,lem:blockcrit}). The neighbour blocks matter only when a port
compares its gadget partner with an agent from another gadget; this is captured
by \Cref{lem:hunger}.
\begin{definition}[states]\label{def:states}
For $t\in\{0,\dots,k-1\}$, the \emph{state} $t$ of the gadget of $v$ is the
perfect matching
  $M^t_v=\bigl\{\{\mm{v}{i},\ww{v}{i+t}\}:0\le i\le k-1\bigr\}.$
\end{definition}

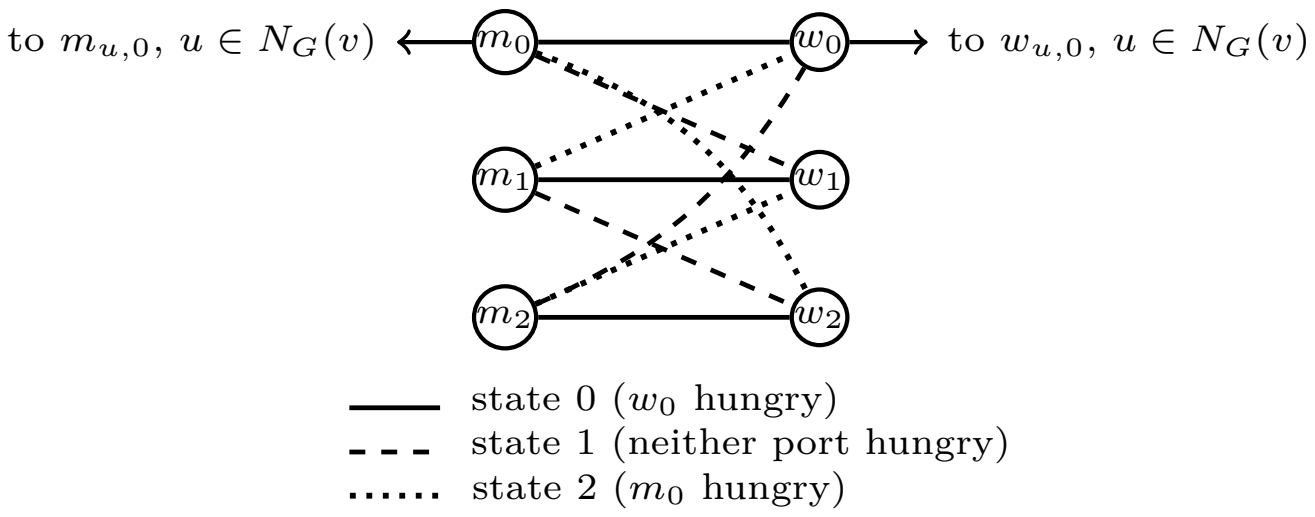
\begin{figure}[t]
\centering
\begin{tikzpicture}[scale=0.65,font=\scriptsize,
  agent/.style={circle,draw,thick,minimum size=2.5mm,inner sep=0pt},
  s0/.style={line width=0.9pt},
  s1/.style={line width=0.9pt,dashed},
  s2/.style={line width=1.1pt,dotted}]

\node[agent] (m0) at (0,1.4)  {$m_0$};
\node[agent] (m1) at (0,0)    {$m_1$};
\node[agent] (m2) at (0,-1.4) {$m_2$};

\node[agent] (w0) at (3.2,1.4)  {$w_0$};
\node[agent] (w1) at (3.2,0)    {$w_1$};
\node[agent] (w2) at (3.2,-1.4) {$w_2$};

\draw[s0] (m0)--(w0);
\draw[s0] (m1)--(w1);
\draw[s0] (m2)--(w2);

\draw[s1] (m0)--(w1);
\draw[s1] (m1)--(w2);
\draw[s1] (m2) to[bend right=18] (w0);

\draw[s2] (m0) to[bend left=22] (w2);
\draw[s2] (m1)--(w0);
\draw[s2] (m2)--(w1);

\draw[thick,->] (m0)--++(-1.1,0)
  node[left]{to $m_{u,0}$, $u\in N_G(v)$};
\draw[thick,->] (w0)--++(1.1,0)
  node[right]{to $w_{u,0}$, $u\in N_G(v)$};

\node[anchor=west] at (-1.8,-2.25)
  {\tikz\draw[line width=0.9pt](0,0)--(6mm,0);
   \ state $0$ ($w_0$ hungry)};

\node[anchor=west] at (-1.8,-2.7)
  {\tikz\draw[line width=0.9pt,dashed](0,0)--(6mm,0);
   \ state $1$ (neither port hungry)};

\node[anchor=west] at (-1.8,-3.15)
  {\tikz\draw[line width=1.1pt,dotted](0,0)--(6mm,0);
   \ state $2$ ($m_0$ hungry)};

\end{tikzpicture}

\caption{The two-port Latin-square gadget for $k=3$ and its three pairwise
edge-disjoint states. Dropping the vertex index, the original lists are
$m_0:w_0\succ w_1\succ[\text{$m$-block}]\succ w_2$,
$m_1:w_1\succ w_2\succ w_0$, $m_2:w_2\succ w_0\succ w_1$ and
$w_0:m_1\succ m_2\succ[\text{$w$-block}]\succ m_0$,
$w_1:m_2\succ m_0\succ m_1$, $w_2:m_0\succ m_1\succ m_2$.
The ports $m_0$ and $w_0$ are the only agents with neighbours in other
gadgets; the arrows indicate their neighbour blocks.}
\label{fig:latin}
\end{figure}

Distinct states are edge-disjoint, since the pair
$\{\mm{v}{i},\ww{v}{i+t}\}$ uniquely determines $t$. For $k=3$, these states
are illustrated in \Cref{fig:latin}.

A port is called \emph{hungry} in a state if its neighbour block is non-empty
and the port prefers every agent of its neighbour block to its partner in that
state. Requiring a non-empty block avoids a vacuous notion of hunger: the ports
of an isolated vertex have empty neighbour blocks and are never hungry. This
loses nothing, since such ports lie on no coupling edge.

\begin{restatable}[$\star$]{lemma}{rstlemhunger}\label{lem:hunger}
If $v$ has at least one neighbour, then the port $\mm{v}{0}$ is hungry exactly
in state $k-1$, and the port $\ww{v}{0}$ is hungry exactly in state $0$; if
$v$ is isolated, neither port is hungry. In every state, a port that is not
hungry prefers its partner to every agent of its neighbour block.
\end{restatable}

A perfect matching between the men and women of a gadget is called
\emph{internally stable} if no pair of agents within the gadget blocks it.
By \Cref{lem:latin}, the internally stable perfect matchings are exactly the
$k$ states. Moreover, by \Cref{lem:contained}, no stable matching of the whole
instance matches an agent to an agent outside its own gadget. Thus, every stable
matching assigns one of the $k$ states to each gadget, and the only interaction
between gadgets is through their ports.

Let $\sigma(v)$ denote the state assigned to the gadget of $v$. For an edge
$\{u,v\}\in E$, the coupling edges can block only in the following two cases:
\[
\begin{aligned}
  \sigma(u)=\sigma(v)=k-1 &\quad\text{for the $m$-coupling edge},\\
  \sigma(u)=\sigma(v)=0   &\quad\text{for the $w$-coupling edge}.
\end{aligned}
\]
Indeed, these are precisely the states in which the corresponding ports are
hungry, by \Cref{lem:hunger}. No other combination of states creates a blocking
coupling edge. Thus, once the state of each gadget is fixed, stability of the
whole instance is determined by these two conditions. The next lemmas make
these claims precise.

\subsection{Stable matchings of a single gadget}

Restricted to one gadget, the original lists form a cyclic, Latin-square
Stable Marriage instance; such cyclic instances are a well-known example of
Stable Marriage instances with exactly $k$ pairwise edge-disjoint stable
matchings. Here, the $k$ states are the $k$ cyclic shifts of the fixed perfect
matching $M^0_v=\{\{\mm{v}{i},\ww{v}{i}\}:0\le i\le k-1\}$, and they are
exactly the internally stable perfect matchings of the gadget
(\Cref{lem:latin}); for completeness, we give a short proof in Appendix~\ref{app:gadget}. Since distinct states are edge-disjoint, two stable matchings
of the whole instance are edge-disjoint exactly when they choose different
states at every vertex (\Cref{lem:latinchar}).

It is convenient to describe a perfect matching between the men and women of
one gadget by \emph{shifts}. We say that man $\mm{v}{i}$ has shift
$t_i\in\{0,\dots,k-1\}$ if he is matched to $\ww{v}{i+t_i}$. For a woman
$\ww{v}{j}$ and a man $\mm{v}{\ell}$, we call $j-\ell \bmod k$ the
\emph{shift of $\mm{v}{\ell}$ relative to $\ww{v}{j}$}; it is the shift
$\mm{v}{\ell}$ would have if he were matched to $\ww{v}{j}$.

\begin{restatable}[$\star$]{lemma}{rstlemshift}\label{lem:shift}
Restricted to the agents of one gadget, $\mm{v}{i}$ ranks
$\ww{v}{i+s}$ in position $s$, while $\ww{v}{j}$ ranks
$\mm{v}{j-u}$ in position $k-1-u$, where positions are counted from $0$.
Consequently, a man prefers women that give him a smaller shift, whereas a
woman prefers men with a larger shift relative to her.
\end{restatable}

\begin{restatable}[$\star$]{lemma}{rstlemblockcrit}\label{lem:blockcrit}
Let $P$ be a perfect matching between the men and the women of the gadget of $v$,
with shifts $t_0,\dots,t_{k-1}$. Let $0\le s\le k-1$ with $s\neq t_i$, and let
$\mm{v}{\ell}$ be the partner  of $\ww{v}{i+s}$ in $P$. Then the pair
$\{\mm{v}{i},\ww{v}{i+s}\}$ blocks $P$ within the gadget if and only if
$t_\ell<s<t_i$.
\end{restatable}

\begin{restatable}[$\star$]{lemma}{rstlemlatin}\label{lem:latin}
The internally stable perfect matchings between the men and the women of the gadget
of $v$, that is, those that admit no blocking pair of gadget agents, are exactly the
states $M^0_v,\dots,M^{k-1}_v$.
\end{restatable}

\subsection{Stable matchings of the whole instance}

The next lemma is the key property of the construction: no stable matching can leave a gadget. Thus, coupling edges can be blocking pairs, but they are never used in a stable matching.

\begin{restatable}[$\star$]{lemma}{rstlemcontained}\label{lem:contained}
Let $M$ be a stable matching of $I_k(G)$ or of $I^{\mathrm{c}}_k(G)$. Then every
agent is matched by $M$ to an agent of its own gadget. In particular, $M$
contains no coupling edge and no tail pair.
\end{restatable}
\Cref{lem:contained} now implies that every stable matching is obtained by
choosing one state for each gadget. The following lemma makes this precise.
\begin{restatable}[$\star$]{lemma}{rstlemlatinforce}\label{lem:latinforce}
Let $M$ be a stable matching of $I_k(G)$ or $I^{\mathrm{c}}_k(G)$. Then, for every
$v\in V$, the pairs of $M$ with both endpoints in the gadget of $v$ form one of
the states $M_v^0,\dots,M_v^{k-1}$.
\end{restatable}

For a map $\sigma:V\to\{0,\dots,k-1\}$, let
$M_\sigma=\bigcup_{v\in V}M^{\sigma(v)}_v$. For
$a\in\{0,\dots,k-1\}$, we define
$\sigma^{-1}(a)=\{v\in V:\sigma(v)=a\}$.

\begin{restatable}[$\star$]{lemma}{rstlemlatinchar}\label{lem:latinchar}
The stable matchings of $I_k(G)$ and of $I^{\mathrm{c}}_k(G)$ are exactly the
matchings $M_\sigma$, where $\sigma:V\to\{0,\dots,k-1\}$ and
$\sigma^{-1}(0)$ and $\sigma^{-1}(k-1)$ are both independent sets of $G$.
Moreover, $M_\sigma$ and $M_\tau$ are edge-disjoint if and only if
$\sigma(v)\neq\tau(v)$ for every $v\in V$.
\end{restatable}

Thus the stable matchings of $I_k(G)$, and equally of $I^{\mathrm{c}}_k(G)$, are
in bijection with the maps $\sigma:V\to\{0,\dots,k-1\}$ for which
$\sigma^{-1}(0)$ and $\sigma^{-1}(k-1)$ are independent. Moreover, $M_\sigma$
and $M_\tau$ are edge-disjoint exactly when the maps differ at every vertex,
that is, $\sigma(v)\neq\tau(v)$ for every $v\in V$; it is not enough that
$\sigma\neq\tau$, which only requires them to differ at some vertex. If $V\neq\emptyset$, every
$M_\sigma$ is non-empty, so pairwise edge-disjoint matchings $M_\sigma$ are
automatically pairwise distinct. If $V=\emptyset$, the instance has no agents
and its only matching is the empty one, so it never admits two distinct stable
matchings; this degenerate case is excluded explicitly below. From now on we
can forget about agents and preference lists and work with these maps only.
\section{Hardness for every fixed \texorpdfstring{$c\ge 2$}{c >= 2}}\label{sec:hardness}
We prove NP-hardness of SRI and SRP for every $c\ge2$ by a reduction from
\COL{2c}. Let $c\ge2$, and let $G=(V,E)$ be an instance of
\COL{2c}. Throughout this section we assume $V\neq\emptyset$; this is no
restriction, since the graph without vertices is trivially $2c$-colourable and
the reduction can map it to a fixed yes-instance, for example
$I_{c+1}(K_1)$, respectively $I^{\mathrm{c}}_{c+1}(K_1)$
(\Cref{lem:color_to_matchings}). We construct $I_{c+1}(G)$
using the two-port gadget with
$k=c+1$ states introduced in \Cref{subsec:construction}: each vertex
$v\in V$ is replaced by one copy of the gadget, and for every edge
$\{u,v\}\in E$, the corresponding ports are connected by the coupling edges
of the construction. For the complete-list case, we use the completed
instance $I^{\mathrm{c}}_{c+1}(G)$ defined in
\Cref{subsec:construction}. In both cases, the target is to find $c$
pairwise edge-disjoint stable matchings.

By \Cref{lem:latinchar}, the stable matchings of the constructed instance
correspond to the state maps $\sigma:V\to\{0,\dots,c\}$ for which
$\sigma^{-1}(0)$ and $\sigma^{-1}(c)$ are independent sets of $G$. Moreover, $c$
such stable matchings are pairwise edge-disjoint exactly when their state
maps take pairwise distinct values at every vertex.

\begin{figure}[t]
\centering
\begin{tikzpicture}[font=\scriptsize,
  agent/.style={circle,draw,thick,fill=white,minimum size=5.5mm,inner sep=0pt},
  port/.style={agent,fill=black!12},
  one/.style={line width=1pt},
  two/.style={line width=1pt,dashed},
  cpl/.style={line width=0.7pt,densely dotted}]
\foreach \v/\x in {u/0,v/4.6,x/9.2}{
  \node[port]  (m\v0) at (\x,1.7)     {$m_0$};
  \node[agent] (m\v1) at (\x+1.1,1.7) {$m_1$};
  \node[agent] (m\v2) at (\x+2.2,1.7) {$m_2$};
  \node[port]  (w\v0) at (\x,0)       {$w_0$};
  \node[agent] (w\v1) at (\x+1.1,0)   {$w_1$};
  \node[agent] (w\v2) at (\x+2.2,0)   {$w_2$};
}

\foreach \i in {0,1,2} \draw[one] (mu\i)--(wu\i);
\draw[two] (mu0)--(wu1) (mu1)--(wu2) (mu2)--(wu0);

\foreach \i in {0,1,2} \draw[two] (mv\i)--(wv\i);
\draw[one] (mv0)--(wv1) (mv1)--(wv2) (mv2)--(wv0);

\draw[one] (mx0)--(wx2) (mx1)--(wx0) (mx2)--(wx1);
\draw[two] (mx0)--(wx1) (mx1)--(wx2) (mx2)--(wx0);

\draw[cpl] (mu0) to[bend left=28] (mv0);
\draw[cpl] (mv0) to[bend left=28] (mx0);
\draw[cpl] (mu0) to[bend left=33] (mx0);
\draw[cpl] (wu0) to[bend right=28] (wv0);
\draw[cpl] (wv0) to[bend right=28] (wx0);
\draw[cpl] (wu0) to[bend right=33] (wx0);
\node[anchor=west] at (11.65,1.25) {$x$: colour $3$};
\node[anchor=west] at (11.65,0.85) {$M_1$: state $2$};
\node[anchor=west] at (11.65,0.45) {$M_2$: state $1$};
\node[anchor=west] at (7.05,1.25) {$v$: colour $2$};
\node[anchor=west] at (7.05,0.85) {$M_1$: state $1$};
\node[anchor=west] at (7.05,0.45) {$M_2$: state $0$};
\node[anchor=west] at (2.45,1.25) {$u$: colour $1$};
\node[anchor=west] at (2.45,0.85) {$M_1$: state $0$};
\node[anchor=west] at (2.45,0.45) {$M_2$: state $1$};
\end{tikzpicture}
\caption{The instance $I_3(G)$ for $c=2$ when $G$ is a triangle on $u,v,x$. Each
vertex is replaced by one gadget, whose ports $m_0$ and $w_0$ are shaded. The
dotted edges are the coupling edges: one $m$-coupling edge (top) and one
$w$-coupling edge (bottom) for every edge of $G$. The solid and the dashed edges
form two edge-disjoint stable matchings $M_1$ and $M_2$, obtained from the
proper colouring that assigns the colours $1,2,3$ to $u,v,x$. No two adjacent
gadgets are in the same hungry state ($0$ or $2$) in the same matching, so no
coupling edge blocks.}
\label{fig:coupled}
\end{figure}
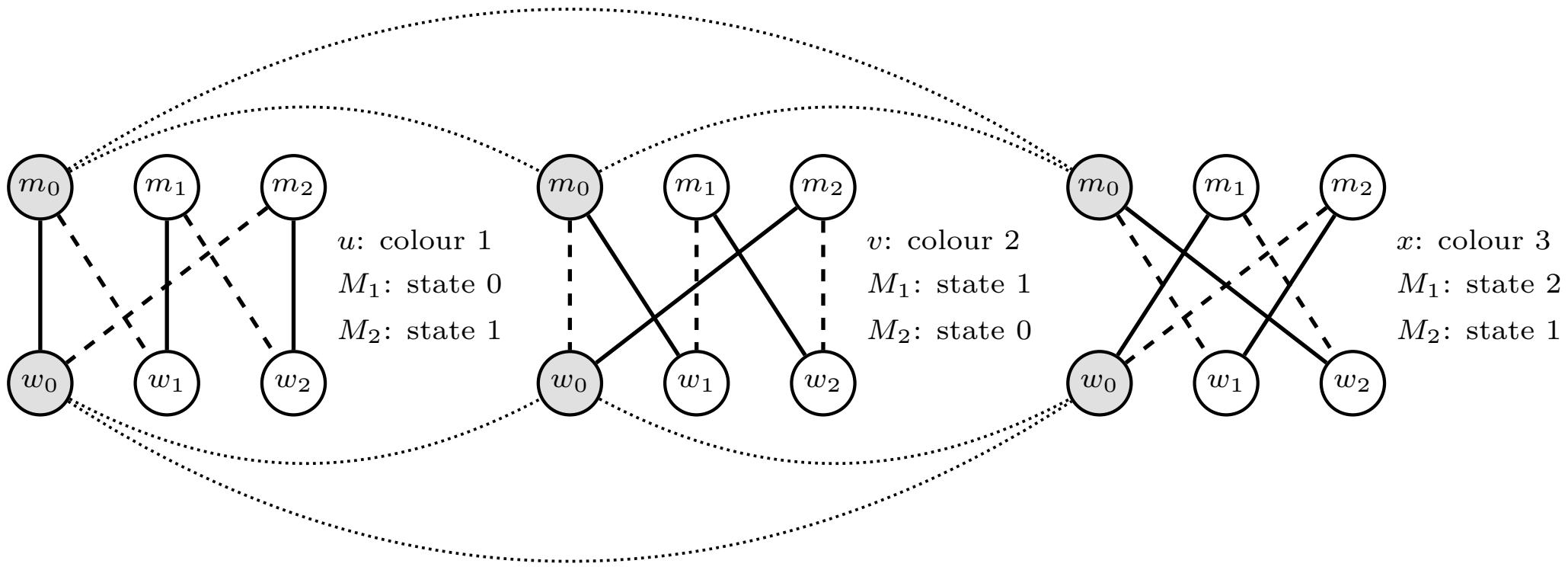

\subparagraph*{The smallest case: $c=2$.}
Before giving the general argument, we illustrate it for $c=2$. Then $k=3$, so
each gadget consists of six agents, and the
reduction is from \COL{4}. Dropping the vertex index, the original lists are
\[
\begin{array}{r@{\ }l@{\qquad\qquad}r@{\ }l}
m_0: & w_0\succ w_1\succ[\,m\text{-block}\,]\succ w_2 &
w_0: & m_1\succ m_2\succ[\,w\text{-block}\,]\succ m_0\\[2pt]
m_1: & w_1\succ w_2\succ w_0 &
w_1: & m_2\succ m_0\succ m_1\\[2pt]
m_2: & w_2\succ w_0\succ w_1 &
w_2: & m_0\succ m_1\succ m_2 .
\end{array}
\]
Here the $m$-block contains the agents $\mm{u}{0}$ and the $w$-block contains
the agents $\ww{u}{0}$ for neighbours $u$ of the vertex. The three states are
$M^t=\{m_0w_t,m_1w_{1+t},m_2w_{2+t}\}$ for $t\in\{0,1,2\}$, with indices
modulo $3$. By \Cref{lem:hunger}, for a vertex with at least one neighbour,
$w_0$ is hungry exactly in state $M^0$,
$m_0$ exactly in state $M^2$, and neither port is hungry in state $M^1$.

Two edge-disjoint stable matchings $M_1$ and $M_2$ leave exactly one of the three
states unused at each vertex. Hence every vertex is in state $0$ or in state $2$
in at least one of them, which gives four possible labels: state $0$ in $M_1$,
state $0$ in $M_2$, state $2$ in $M_1$, and state $2$ in $M_2$. Two adjacent
vertices cannot have the same label, since otherwise a coupling edge would block
$M_1$ or $M_2$. Choosing one label for every vertex therefore gives a proper
$4$-colouring of $G$. \Cref{fig:coupled} shows an example.

\subparagraph*{The general case.}
We use the following labels to record which matching, if any, uses each of
the two hungry states. The next lemma gives the basic correspondence between
these labels and state maps. We then prove the two directions of the
reduction: a proper $2c$-colouring yields $c$ pairwise edge-disjoint stable
matchings, and conversely, $c$ pairwise edge-disjoint stable matchings yield
a proper $2c$-colouring.
\begin{restatable}[$\star$]{lemma}{rstlemlabels}\label{lem:labels}
Let $\sigma_1,\dots,\sigma_c:V\to\{0,\dots,c\}$ be maps such that
$\sigma_1(v),\dots,\sigma_c(v)$ are pairwise distinct for every $v\in V$.
For each $v\in V$, define
\[
a(v)=
\begin{cases}
r & \text{if }\sigma_r(v)=0,\\
\blk & \text{if }\sigma_s(v)\neq0\text{ for all }s\in[c],
\end{cases}
\]
and define
\[
b(v)=
\begin{cases}
r & \text{if }\sigma_r(v)=c,\\
\blk & \text{if }\sigma_s(v)\neq c\text{ for all }s\in[c].
\end{cases}
\]
Both labels are well defined, since the values $\sigma_1(v),\dots,\sigma_c(v)$
are pairwise distinct. Moreover, for every $v\in V$, at most one of $a(v),b(v)$ equals $\blk$, and
$a(v)\neq b(v)$ whenever both lie in $[c]$.

Conversely, suppose that for every $v\in V$ we are given
$a(v),b(v)\in[c]\cup\{\blk\}$ such that at most one of them is $\blk$ and
$a(v)\neq b(v)$ whenever both lie in $[c]$. Then there exist maps
$\sigma_1,\dots,\sigma_c:V\to\{0,\dots,c\}$ that are pairwise distinct at
every vertex and induce the given labels.
\end{restatable}

We first prove the forward direction of the reduction, from a proper
$2c$-colouring to $c$ pairwise edge-disjoint stable matchings.

\begin{lemma}
\label{lem:color_to_matchings}
Let $c\ge2$ and let $G=(V,E)$ be a graph with $V\neq\emptyset$ and a proper
colouring $\chi:V\to[2c]$. Then both $I_{c+1}(G)$ and
$I^{\mathrm{c}}_{c+1}(G)$ admit $c$ pairwise edge-disjoint stable
matchings.
\end{lemma}

\begin{proof}
For each vertex $v$, use its colour to specify which matching, if any,
places $v$ in one of the two hungry states. If $\chi(v)\le c$, set
$(a(v),b(v))=(\chi(v),\blk)$. If $\chi(v)>c$, set
$(a(v),b(v))=(\blk,\chi(v)-c)$.
These labels satisfy the conditions of \Cref{lem:labels}, since exactly one of
$a(v)$ and $b(v)$ is $\blk$. Hence there are
maps $\sigma_1,\dots,\sigma_c:V\to\{0,\dots,c\}$ that are pairwise distinct
at every vertex and satisfy $\sigma_r(v)=0$ iff $a(v)=r$, and
$\sigma_r(v)=c$ iff $b(v)=r$.
In particular, $\sigma_r^{-1}(0)\subseteq\chi^{-1}(r)$ and
$\sigma_r^{-1}(c)\subseteq\chi^{-1}(c+r)$.

Since $\chi$ is a proper colouring, every colour class is an independent
set. Thus $\sigma_r^{-1}(0)$ and $\sigma_r^{-1}(c)$ are independent, so
$M_{\sigma_r}$ is stable by \Cref{lem:latinchar}. The maps are pairwise
distinct at every vertex, so the same lemma implies that
$M_{\sigma_1},\dots,M_{\sigma_c}$ are pairwise edge-disjoint. Since
$V\neq\emptyset$, these matchings are non-empty and hence also pairwise
distinct.
\end{proof}

We next prove the reverse direction: any $c$ pairwise edge-disjoint stable
matchings induce a proper $2c$-colouring of $G$.

\begin{lemma}
\label{lem:matchings_to_color}
Let $c\ge2$ and let $G=(V,E)$ be a graph. If $I_{c+1}(G)$ admits $c$ pairwise
edge-disjoint stable matchings, then $G$ has a proper colouring with $2c$ colours.
The same holds if $I^{\mathrm{c}}_{c+1}(G)$ admits
$c$ pairwise edge-disjoint stable matchings.
\end{lemma}

\begin{proof}
Let $M_1,\dots,M_c$ be pairwise edge-disjoint stable matchings. By
\Cref{lem:latinchar}, $M_r=M_{\sigma_r}$ for maps
$\sigma_r:V\to\{0,\dots,c\}$ such that $\sigma_r^{-1}(0)$ and
$\sigma_r^{-1}(c)$ are independent. Since $M_1,\dots,M_c$ are pairwise
edge-disjoint, the same lemma implies that the values
$\sigma_1(v),\dots,\sigma_c(v)$ are pairwise distinct for every $v\in V$.

Let $a,b$ be the labels of \Cref{lem:labels}, and define
$\chi(v)=a(v)$ if $a(v)\neq\blk$, and
$\chi(v)=c+b(v)$ otherwise. This is well defined because $a(v)$ and
$b(v)$ are not both $\blk$, and $\chi(v)\in[2c]$.

Let $\{u,v\}\in E$. If $\chi(u)=\chi(v)=r\le c$, then
$\sigma_r(u)=\sigma_r(v)=0$. If $\chi(u)=\chi(v)=c+r$, then
$\sigma_r(u)=\sigma_r(v)=c$. Both cases contradict the independence of
$\sigma_r^{-1}(0)$ or $\sigma_r^{-1}(c)$, respectively. Hence $\chi$ is a
proper $2c$-colouring.
\end{proof}

\begin{theorem}\label{thm:main2}
For every fixed $c\ge2$, $c$-\MDS{SRI} and $c$-\MDS{SRP} are
NP-complete. More precisely, the problems remain NP-hard when
restricted to instances of the form $I_{c+1}(G)$ and
$I^{\mathrm{c}}_{c+1}(G)$, where $G$ is an arbitrary input graph
for \COL{2c} with at least one vertex.
\end{theorem}

\begin{proof}
Membership in NP follows from \Cref{lem:np}. For hardness, we reduce from
\COL{2c}, which is NP-complete since $2c\ge4$. Given $G$, we may assume
$V\neq\emptyset$, as explained at the beginning of this section, and construct
$I_{c+1}(G)$ or $I^{\mathrm{c}}_{c+1}(G)$ with target $c$. The constructed
instance has $2(c+1)|V|$ agents and $O(c^2|V|+|E|)$ original acceptable
pairs, so for fixed $c$ it can be constructed in polynomial time. By
\Cref{lem:color_to_matchings} and \Cref{lem:matchings_to_color}, $G$ is
$2c$-colourable if and only if the constructed instance has $c$ pairwise
edge-disjoint stable matchings.
\end{proof}

\section{Consequences}\label{sec:consequences}

We first prove \Cref{thm:main}, which we restate here.

\main*

\begin{proof}
For fixed
$c\ge2$, NP-completeness follows from \Cref{thm:main2}. If $c$ is part of
the input, membership in NP follows from \Cref{lem:np}, and hardness follows from the
case $c=2$ by mapping $I$ to $(I,2)$.
\end{proof}

\subparagraph*{Preferences with ties.}
In an SR instance with ties, the preference list of an agent $x$ is a weak
order on $O(x)$, so several agents may be tied. We write $y\succeq_x z$ if
$x$ prefers $y$ to $z$ or ranks them equally, and $y\succ_x z$ if $x$
strictly prefers $y$ to $z$; as before, every acceptable agent is strictly
preferred to $\bot$.

Three standard notions of stability are used. Let $M$ be a matching and let
$\{x,y\}\notin M$ be an acceptable pair. The pair
\begin{itemize}
  \item \emph{blocks $M$ weakly} if $y\succ_x M(x)$ and $x\succ_y M(y)$;
  \item \emph{blocks $M$ strongly} if
        $y\succ_x M(x)$ and $x\succeq_y M(y)$, or
        $y\succeq_x M(x)$ and $x\succ_y M(y)$;
  \item \emph{blocks $M$ in the super sense} if
        $y\succeq_x M(x)$ and $x\succeq_y M(y)$.
\end{itemize}
The matching $M$ is \emph{weakly stable}, \emph{strongly stable}, or
\emph{super-stable} if no acceptable pair blocks it weakly, strongly, or in
the super sense, respectively.

For $c=1$, these notions lead to different computational complexity:
deciding whether a weakly stable matching exists is NP-complete, already for
complete lists~\cite{Ronn90},
whereas a super-stable matching~\cite{IrvingManlove02} and a strongly stable
matching~\cite{Scott05,Kunysz16} can be found in polynomial time whenever one
exists.

\begin{restatable}[$\star$]{corollary}{rstcorties}\label{cor:ties}
For every fixed $c\ge2$ and each of weak, strong, and super-stability, it is
NP-complete to decide whether an SR instance with ties admits $c$ pairwise
edge-disjoint stable matchings, both for incomplete and for complete preference
lists. For $c=1$, the problem is polynomial-time solvable under strong and
super-stability, whereas under weak stability it is NP-complete already for
complete lists~\cite{Ronn90}, and hence also for incomplete lists.
\end{restatable}

 We next show that the hardness persists for instances with bounded preference-list length. Indeed, only the ports of $I_{c+1}(G)$ have lists longer than $c+1$, by at most the degree of their vertex, and by \Cref{sec:prelim}, \COL{2c} is NP-complete for maximum degree at most~$\delta_{2c}$. 

\begin{restatable}[$\star$]{corollary}{rstcorbounded}\label{cor:bounded}
For every fixed $c\ge2$, $c$-\MDS{SRI} is NP-complete on instances
with
$\Delta(I)\le 3c+\lceil\sqrt{2c}\,\rceil$.
In particular, $2$-\MDS{SRI} is NP-complete for
$\Delta(I)\le8$.
\end{restatable}
We next turn to approximating the maximum number of pairwise edge-disjoint
stable matchings. Since $\OPT(I)$ is an integer that is at least $1$ whenever
$I$ admits a stable matching, an algorithm with approximation ratio below $2$
would decide whether $\OPT(I)\ge2$, so \Cref{thm:main2} already rules out such
algorithms unless $\mathrm{P}=\mathrm{NP}$. Combining the construction for $c=2$
with the hardness of colouring $3$-colourable graphs with $4$
colours~\cite{KhannaLinialSafra00} yields the stronger factor~$3$.
\begin{restatable}[$\star$]{corollary}{rstcorapx}\label{cor:apx}
It is NP-hard to distinguish SRI instances, and SRP instances, with
$\OPT(I)=1$ from those with $\OPT(I)\ge2$, even on instances known to admit a
stable matching. Moreover, unless $\mathrm{P}=\mathrm{NP}$, there is no
polynomial-time algorithm that, given an SRI or SRP instance $I$ admitting a
stable matching, outputs a family of at least $\OPT(I)/\alpha$ pairwise
edge-disjoint stable matchings for any $\alpha<3$.
\end{restatable}

\Cref{cor:apx} is the best bound obtainable from instances of the form
$I_k(G)$: for every $k\ge3$ and every graph $G$ with $V\neq\emptyset$, we have
$k-2\le\OPT(I_k(G))\le k$, so these instances cannot exhibit a gap larger than
$k/(k-2)\le3$, with equality only for $k=3$. Indeed, the $k-2$ constant maps
$\sigma\equiv1,\dots,\sigma\equiv k-2$ avoid both hungry states and are
pairwise distinct at every vertex, so they give $k-2$ pairwise edge-disjoint
stable matchings by \Cref{lem:latinchar}; conversely, by the same lemma, there
are at most $k$ pairwise edge-disjoint stable matchings. Consequently,
establishing an inapproximability factor larger than $3$ would require a
different reduction; see the open problems in \Cref{sec:conclusion}.

Finally, \Cref{thm:main2} also determines the parameterised complexity with
respect to the number $c$ of matchings: since the problem is NP-hard already for
$c=2$, it is para-NP-hard when parameterised by $c$.

\begin{restatable}[$\star$]{corollary}{rstcorxp}\label{cor:xp}
Unless $\mathrm{P}=\mathrm{NP}$, the problems \MDS{SRI} and \MDS{SRP} are not in
XP when parameterised by the number $c$ of matchings. In particular, neither
problem is fixed-parameter tractable when parameterised by $c$.
\end{restatable}

\section{Algorithms}\label{sec:algorithms}

By \Cref{cor:bounded}, the problem remains NP-hard even for $c=2$ and
preference lists of length at most $8$; thus neither fixing $c$ nor bounding
the list length makes it tractable. We therefore turn to the treewidth of the
acceptability graph, combined with the list length or the number of stable
partners. In \Cref{sec:bounds}, we show that, whenever some pair is acceptable,
the number of pairwise edge-disjoint stable matchings is at most the minimum of
the maximum list length and the treewidth, which yields a simple approximation
algorithm. In \Cref{sec:dp}, we give a dynamic program over tree decompositions
showing that the problem, with $c$ part of the input, is fixed-parameter
tractable parameterised by the treewidth plus the maximum list length, and more
generally by the treewidth plus the maximum number of stable partners of an
agent; it also gives an XP algorithm parameterised by the treewidth alone.
Whether treewidth alone suffices for fixed-parameter tractability is open; in
Appendix~\ref{sec:twopen}, we show that two edge-disjoint stable matchings form
alternating cycles, so an agent's two partners are joined by a path avoiding it,
ruling out the most natural selector gadget for W[1]-hardness.

We use the notation introduced in \Cref{sec:prelim}. In particular, $G_I$ denotes the acceptability graph, $\Delta(I)$ the maximum list length, $\tw(I)$ the treewidth of $G_I$, $S(I)$ the matched set, $\SP(x)$ the set of stable partners of an agent $x$, and $s(I)=\max_x |\SP(x)|$.

\subsection{Upper bounds on the optimum and approximation}\label{sec:bounds}

\begin{restatable}[$\star$]{lemma}{rstlemoptbound}\label{lem:optbound}
Let $I$ be an SRI instance that admits a stable matching and has at least one
acceptable pair, and let $S=S(I)$ be its matched set. Then $S\neq\emptyset$ and
  $\OPT(I)\ \le\ \min_{x\in S}|\SP(x)|\ \le\ \min\{\Delta(I),\tw(I)\}.$

\end{restatable}

\begin{restatable}[$\star$]{proposition}{rstpropapprox}\label{prop:approx}
Let $I$ be an SRI instance admitting a stable matching. Then
$\OPT(I)\le\max\{1,\min\{\Delta(I),\tw(I)\}\}$. Moreover, a single run of Irving's algorithm~\cite{Irving85,GusfieldIrving89}, which outputs
one stable matching, gives a
$\max\{1,\min\{\Delta(I),\tw(I)\}\}$-approximation in $O(n^2)$ time, where
$n$ is the number of agents. If $I$ has no
acceptable pair, this algorithm is optimal.
\end{restatable}

\Cref{prop:approx} bounds the approximation factor from above; conversely, by
\Cref{cor:apx}, unless $\mathrm{P}=\mathrm{NP}$, no polynomial-time algorithm
can approximate $\OPT$ within a factor strictly smaller than $3$. Moreover, \Cref{lem:optbound} gives the sharper bound
$\OPT(I)\le\min_{x\in S(I)}|\SP(x)|$,
whose right-hand side can be computed in polynomial time by
\Cref{lem:stablepairs}. The bound $\OPT(I)\le\tw(I)$ is also used in the
dynamic program below: it allows us to assume that the number $c$ of matchings
is at most the width of the given tree decomposition (Step~\ref{step:bound} of
Algorithm~\ref{alg:dp} in Appendix~\ref{app:dp}).

\subsection{A dynamic program over tree decompositions}\label{sec:dp}

We describe a dynamic program that additionally takes, for each agent, a set of
candidate values for its partner. We obtain the two main algorithmic results by
choosing these sets in two different ways.
 
\subparagraph*{Positions and candidate values.}
For agents $x$ and $y\in O(x)$, let $\pos_x(y)\in\{1,\dots,|O(x)|\}$ denote the
position of $y$ in the original preference list of $x$, counted from $1$. For
$1\le r\le |O(x)|$, let $x[r]$ denote the agent in position $r$. Thus, $x$
prefers $x[r]$ to $x[r']$ if and only if $r<r'$.
 
For a matching $M$, let the \emph{value} of an agent $x$ in $M$ be
$\nu_M(x)=\pos_x(M(x))$ if $x$ is matched in $M$, and $\nu_M(x)=\bot$ otherwise.
A \emph{domain assignment} assigns to each agent $x$ a set
$D(x)\subseteq\{\bot,1,\dots,|O(x)|\}$ of \emph{candidate values}. We call a
domain assignment \emph{faithful} if $\nu_M(x)\in D(x)$ for every stable matching
$M$ of $I$ and every agent $x$.
 
We use the following two faithful domain assignments. The \emph{full} assignment
is given by $D_{\mathrm{full}}(x)=\{\bot,1,\dots,|O(x)|\}$, and satisfies
$|D_{\mathrm{full}}(x)|\le\Delta(I)+1$. For instances admitting a stable matching,
the \emph{stable-partner} assignment is defined by
$D_{\SP}(x)=\{\pos_x(y):y\in\SP(x)\}$ for $x\in S(I)$ and
$D_{\SP}(x)=\{\bot\}$ for $x\notin S(I)$. In this case,
$|D_{\SP}(x)|\le\max\{1,s(I)\}$.
 
The full assignment is faithful by definition. For the stable-partner assignment,
by \Cref{prop:rural}, an agent in $S(I)$ is matched in every stable matching, and
hence to a stable partner, while an agent outside $S(I)$ is unmatched in every
stable matching.
 
\begin{restatable}[$\star$]{lemma}{rstlemstablepairs}\label{lem:stablepairs}
Given an SRI instance with $n$ agents and $m$ acceptable pairs, one can decide
in time $O((n+m)^2)$ whether it admits a stable matching and, if so, compute its
matched set, all its stable pairs, and the assignment $D_{\SP}$.
\end{restatable}
 
\subparagraph*{The idea of the dynamic program.}
Stability and edge-disjointness are local: whether an acceptable pair $\{x,y\}$
lies in, or blocks, a matching $M_j$ depends only on $\nu_{M_j}(x)$ and
$\nu_{M_j}(y)$. Algorithm~\ref{alg:dp}, given in Appendix~\ref{app:dp}, therefore processes a nice tree
decomposition of $G_I$ bottom-up and stores, for each node, the feasible
\emph{profiles}, which assign to every agent $x$ of the bag and every $j\in[c]$ a
value $\rho_j(x)\in D(x)$. Each pair is checked once, when it is introduced: its
endpoints must agree on which matching, if any, contains it; it lies in at most one
matching; and it blocks none of them. At the root, a surviving profile certifies
$c$ pairwise edge-disjoint stable matchings, and faithfulness of $D$ ensures that
none is missed.
 
\begin{restatable}[$\star$]{theorem}{rstthmdp}\label{thm:dp}
Let $I$ be an SRI instance on $n$ agents, let $c\ge1$, let $D$ be a faithful domain
assignment with $d=\max_x|D(x)|$, and suppose that a tree decomposition of $G_I$ of
width $w$ with $O(wn)$ nodes is given. Then one can decide whether $I$
admits $c$ pairwise distinct, pairwise edge-disjoint stable matchings in time
$d^{\,c(w+1)}\cdot(w+c)^{O(1)}\cdot n$, plus the time to compute $D$.
\end{restatable}
The preceding result gives an algorithm for a given tree decomposition. We next
remove this assumption and obtain a running-time bound in terms of the treewidth
of the acceptability graph.
 
\begin{restatable}[$\star$]{theorem}{rstthmtw}\label{thm:tw}
Let $I$ be an SRI instance on $n$ agents, let $c\ge1$, and let
$\Delta=\Delta(I)$. Given a tree decomposition of $G_I$ of width $w$ with
$O(wn)$ nodes, one can decide whether $I$ admits $c$ pairwise edge-disjoint stable
matchings in time
$(\Delta+1)^{c(w+1)}\cdot(w+c)^{O(1)}\cdot n$.
Without a given tree decomposition, the problem can be solved in time
$(\Delta+1)^{c(2\tw+2)}\cdot(\tw+c)^{O(1)}\cdot n
+2^{O(\tw)}\cdot n$, where $\tw=\tw(I)$.
\end{restatable}
 
The full domain assignment gives a bound in terms of the maximum list length.
We can improve this bound by restricting the domains to stable partners.
 
\begin{restatable}[$\star$]{theorem}{rstthmsp}\label{thm:sp}
Let $I$ be an SRI instance on $n$ agents, let $c\ge1$, and let $s=s(I)$ be the
maximum number of stable partners of an agent. Given a tree decomposition of $G_I$
of width $w$ with $O(wn)$ nodes, one can decide whether $I$ admits $c$ pairwise
edge-disjoint stable matchings in time
$\max\{1,s\}^{\,c(w+1)}\cdot(w+c)^{O(1)}\cdot n+O((w+1)^2n^2)$, where the
additive term is the time needed to compute $D_{\SP}$ by
\Cref{lem:stablepairs}.
\end{restatable}
 
Since $s(I)\le\Delta(I)$, \Cref{thm:sp} is never worse than \Cref{thm:tw} in the
base of the exponent, and it can be much better: an agent may have many acceptable
partners but only a few stable ones. We now make the parameter dependence explicit.
 
\begin{restatable}[$\star$]{corollary}{rstcortw}\label{cor:tw}
For \MDS{SRI}, where $c$ is part of the input, the following hold.
\begin{enumerate}
  \item\label{it:twdelta} The problem is fixed-parameter tractable parameterised by
        $\tw+\Delta$: it is solvable in time
        $(\Delta+1)^{\min\{\Delta,2\tw+1\}\cdot(2\tw+2)}\cdot(\tw+\Delta)^{O(1)}\cdot
        n+2^{O(\tw)}\cdot n$.
  \item\label{it:tws} The problem is fixed-parameter tractable parameterised by
        $\tw+s$: it is solvable in time
        $s^{\,s(2\tw+2)}\cdot(\tw+s)^{O(1)}\cdot n+2^{O(\tw)}\cdot n+O((\tw+1)^2n^2)$.
  \item\label{it:xp} The problem is in XP parameterised by $\tw$ alone: it is
        solvable in time $n^{O(\tw^2)}+2^{O(\tw)}\cdot n$.
  \item\label{it:xpc} For every fixed $c$, $c$-\MDS{SRI} is solvable in time
        $n^{c(2\tw+2)+O(1)}+2^{O(\tw)}\cdot n$.
\end{enumerate}
\end{restatable}
 
\Cref{cor:tw}(\ref{it:xp}) and~\Cref{cor:tw}(\ref{it:xpc}) are incomparable. For small
fixed $c$, the running time $n^{O(c\cdot\tw)}$ in part~\ref{it:xpc} is better than
the $n^{O(\tw^2)}$ running time in part~\ref{it:xp}. The advantage of
part~\ref{it:xp} is that $c$ need not be fixed, since \Cref{lem:optbound} bounds
$c$ by the treewidth. This contrasts with \Cref{cor:xp}, which shows that the
problem is not in XP parameterised by $c$ alone unless $\mathrm{P}=\mathrm{NP}$.
 
\begin{remark}
 
\Cref{thm:tw,thm:sp}  also hold for SRP instances, but they are not useful in that
setting, since the acceptability graph of an SRP instance is complete and therefore
has treewidth $n-1$.
\end{remark}
\section{Conclusion}\label{sec:conclusion}
 
We have shown that deciding whether a Stable Roommates instance admits $c$
pairwise edge-disjoint stable matchings is
NP-complete for every fixed $c\ge2$, already for two matchings. Since the case
$c=1$ is solvable in polynomial time by Irving's algorithm~\cite{Irving85}, this
settles the complexity for every fixed $c$ and answers the question of Ganesh et
al.~\cite{GaneshEtAl21}; the case $c=3$ was shown independently
in~\cite{GaneshEtAl26}. This contrasts with Stable Marriage, and the contrast is
visible in our construction: the acceptability graph of $I_k(G)$ is bipartite if
and only if $G$ is bipartite (exchange men and women in the gadgets of one side
of a bipartition; conversely, an odd cycle $v_1\cdots v_\ell$ of $G$ yields the
odd cycle $\mm{v_1}{0}\cdots\mm{v_\ell}{0}$ of $m$-coupling edges). In that case
$I_k(G)$ is a Stable Marriage instance and $G$ is $2c$-colourable, so such
instances are always yes-instances, consistent with the linear-time algorithm of
Ganesh et al. On the algorithmic side, the problem is fixed-parameter tractable
parameterised by the treewidth plus the maximum list length, or plus the maximum
number of stable partners, and in XP parameterised by the treewidth alone
(\Cref{cor:tw}).
 
\textbf{Open problems.}
First, the approximability of the maximum number of pairwise edge-disjoint
stable matchings is open between the lower bound $3$ of \Cref{cor:apx} and the
upper bound $\max\{1,\min\{\Delta,\tw\}\}$ of \Cref{prop:approx}; in particular,
it is open whether a constant-factor approximation exists in general. Second, it
is open whether, for fixed $c\ge2$, $c$-\MDS{SRI} is fixed-parameter tractable
parameterised by the treewidth alone (see \Cref{rem:csp} in Appendix~\ref{sec:twopen}). Third, for incomplete
lists, hardness holds for list length $8$ when $c=2$ and $7$ when $c=3$~\cite{GaneshEtAl26}, while
length at most $2$ is polynomial-time solvable by \Cref{cor:tw}; the
intermediate lengths are open. Finally, one may ask for polynomially solvable
classes beyond $c=1$, for instances whose rotation poset has bounded
width.
 
\subparagraph*{Use of AI tools.}
AI tools were used for grammatical corrections and language editing.
The authors reviewed all changes and take full responsibility for the content.

\bibliographystyle{plainurl}
\bibliography{references}

\newpage
\appendix

\section{Omitted proofs from Section~\ref{sec:prelim}}\label{app:prelim}

\restatestmt{rstproprural}{prop:rural}

For completeness, we include the short standard argument.

\begin{proof}
Let $M$ and $M'$ be stable matchings, and suppose for contradiction that some
agent $x_0$ is matched in $M$ but not in $M'$. For $i\ge1$, let $B_i=M$ and
$C_i=M'$ if $i$ is odd, and $B_i=M'$ and $C_i=M$ if $i$ is even. We construct
agents $x_0,x_1,x_2,\dots$ such that, for every $i\ge1$,
\[
\{x_{i-1},x_i\}\in B_i
\quad\text{and}\quad
x_i\succ_{x_{i-1}} C_i(x_{i-1}).
\]
For $i=1$, let $x_1=M(x_0)$; since $x_0$ is unmatched in $M'$, it prefers $x_1$
to $M'(x_0)=\bot$. Now suppose that $x_0,\dots,x_i$ have been constructed. Since
$x_{i-1}$ strictly prefers $x_i$ to $C_i(x_{i-1})$, we have
$C_i(x_{i-1})\neq x_i$, so $\{x_{i-1},x_i\}$ is an acceptable pair not in
$C_i$. As $C_i$ is stable, this pair does not block $C_i$, so $x_i$ does not
prefer $x_{i-1}$ to $C_i(x_i)$. In particular, $x_i$ is matched in $C_i$, since
every acceptable agent is preferred to $\bot$. Moreover,
$C_i(x_i)\neq x_{i-1}$ because $\{x_{i-1},x_i\}\notin C_i$, so, since the lists
are strict, $x_i$ strictly prefers $x_{i+1}:=C_i(x_i)$ to $x_{i-1}$. Then
$\{x_i,x_{i+1}\}\in C_i=B_{i+1}$ and
$x_{i+1}\succ_{x_i}x_{i-1}=B_i(x_i)=C_{i+1}(x_i)$, as required.
 
By construction, every pair $\{x_{i-1},x_i\}$ lies in $B_i\setminus C_i$, and
hence in the symmetric difference $M\triangle M'$. In the graph
$(\Ag,M\triangle M')$, every vertex has degree at most $2$, and $x_0$ has degree
$1$, since it is unmatched in $M'$. Hence, the component of $x_0$ is a path with
endpoint $x_0$. The walk $x_0,x_1,x_2,\dots$ uses only edges of this path and
never immediately returns to the previous vertex, since $x_{i+1}\neq x_{i-1}$.
Therefore, it moves along the path away from $x_0$, and its vertices are pairwise
distinct. This is impossible, since $\Ag$ is finite. Hence every agent matched
in $M$ is matched in $M'$, and by symmetry the converse holds as well.
\end{proof}

\restatestmt{rstlemnp}{lem:np}

\begin{proof}
We first bound the size of a certificate, which is the only point needing care
when $c$ is part of the input. Let $n=|\Ag|$ be the number of agents and $P$ be the set of acceptable pairs of $I$,
so $|P|= O(n^2)$. In a family of pairwise edge-disjoint matchings, at most one
member is empty, and every non-empty member contains at least one pair of $P$,
while no pair is used twice. Hence such a family has at most $|P|+1$ members,
and an algorithm may reject immediately when $c>|P|+1$. Otherwise, a certificate
is a list of $c\le |P|+1$ matchings $M_1,\ldots,M_c$, each a subset of $P$, so
the certificate has size $O(|P|^2)=O(n^4)$, polynomial in the size of $I$.

Verification is straightforward. For each $M_r$, we scan its pairs and check that no agent occurs more than once, so that $M_r$ is a matching. A pair $\{x,y\}$ blocks $M_r$ if and only if $y\succ_x M_r(x)$ and $x\succ_y M_r(y)$, where the comparisons are made using the positions of the partners in the agents' lists; an unmatched agent has no partner and hence prefers every acceptable agent to $\bot$. Finally, we check that the $M_r$ are pairwise edge-disjoint by comparing each pair of matchings. All these checks can be performed in time polynomial in $n$ and $c$.
\end{proof}

\restatestmt{rstlemdegtw}{lem:degtw}

\begin{proof}
Take a tree decomposition of $G$ of width $\tw(G)$ with as few nodes as
possible. If it has a single node, every vertex has all its neighbours in that
bag, so its degree is at most $\tw(G)$. Otherwise, let $\ell$ be a leaf and $t$ be
its neighbour. By minimality $X_\ell\not\subseteq X_t$, so there is a vertex
$v\in X_\ell\setminus X_t$. By~(iii), $X_\ell$ is the only bag containing $v$, so
by~(ii) every neighbour of $v$ lies in $X_\ell$, and
$\deg(v)\le|X_\ell|-1\le\tw(G)$. The second statement follows directly. For the
third, repeatedly delete a vertex of minimum degree; since treewidth does not
increase under deletion, each of the $|V|$ deletions removes at most $\tw(G)$
edges.
\end{proof}

\section{Omitted proofs from Section~\ref{sec:gadget}}\label{app:gadget}

\restatestmt{rstlemhunger}{lem:hunger}

\begin{proof}
If $v$ is isolated, both neighbour blocks are empty, so neither port is hungry
and the last statement holds vacuously. Assume therefore that $v$ has a
neighbour, so that both neighbour blocks are non-empty.
The list of $\mm{v}{0}$ is
$\ww{v}{0}\succ\cdots\succ\ww{v}{k-2}\succ[\,m\text{-block}\,]
\succ\ww{v}{k-1}$, and in state $t$ its partner is $\ww{v}{t}$.
For $t\le k-2$, the partner lies above the whole $m$-block, whereas for
$t=k-1$ it lies below the $m$-block.
The list of $\ww{v}{0}$ is
$\mm{v}{1}\succ\cdots\succ\mm{v}{k-1}\succ[\,w\text{-block}\,]
\succ\mm{v}{0}$, and in state $t$ its partner is $\mm{v}{-t}$.
For $t\ge1$, this is one of
$\mm{v}{1},\dots,\mm{v}{k-1}$ and lies above the $w$-block, whereas for $t=0$
it is $\mm{v}{0}$ and lies below the $w$-block.
\end{proof}

\restatestmt{rstlemshift}{lem:shift}

\begin{proof}
The neighbour blocks do not change the relative order of the agents within
a gadget. Thus, $\mm{v}{i}$ ranks its gadget partners in the order
$\ww{v}{i},\ww{v}{i+1},\dots,\ww{v}{i+k-1}$, so
$\ww{v}{i+s}$ is in position $s$.
Similarly, $\ww{v}{j}$ ranks its gadget partners in the order
$\mm{v}{j+1},\mm{v}{j+2},\dots,\mm{v}{j+k-1},\mm{v}{j}.$

If $u=0$, then $\mm{v}{j-u}=\mm{v}{j}$ is in position $k-1$. If
$1\le u\le k-1$, then $\mm{v}{j-u}=\mm{v}{j+(k-u)}$, which is in position
$(k-u)-1=k-1-u$. Hence $\mm{v}{j-u}$ is in position $k-1-u$.
Since smaller positions are preferred, a man prefers women that give him a
smaller shift, whereas a woman prefers men with a larger shift relative to
her; note that $\mm{v}{j-u}$ has shift $u$ relative to $\ww{v}{j}$.
\end{proof}

\restatestmt{rstlemblockcrit}{lem:blockcrit}

\begin{proof}
By \Cref{lem:shift}, $\mm{v}{i}$ prefers $\ww{v}{i+s}$ to his partner
$\ww{v}{i+t_i}$ if and only if $s<t_i$.
For $\ww{v}{i+s}$, the man $\mm{v}{i}$ corresponds to shift $s$, while her
partner $\mm{v}{\ell}$ corresponds to shift $t_\ell$. By \Cref{lem:shift},
she prefers $\mm{v}{i}$ to $\mm{v}{\ell}$ if and only if
$k-1-s<k-1-t_\ell$, which is equivalent to $t_\ell<s$.
Thus, the pair blocks $P$ exactly when $t_\ell<s<t_i$.
\end{proof}

\restatestmt{rstlemlatin}{lem:latin}

\begin{proof}
Let $P$ be a perfect matching between the men and the women of the gadget of $v$, with
shifts $t_0,\dots,t_{k-1}$. If $P=M^t_v$, then all shifts are equal to $t$, and by
\Cref{lem:blockcrit} a blocking pair would require $t<s<t$. Thus every state is
internally stable.

Conversely, let $P$ be internally stable and let $T=\max_i t_i$. If $T=0$, then
$P=M^0_v$, so assume $T\ge1$.

\begin{claim}\label{cl:shift}
If $t_i=T$ for some $i$, then $t_{i-1}=T$.
\end{claim}

\begin{claimproof}
Let $s=T-1$. Then $s<t_i$, and let $\mm{v}{\ell}$ be the partner of
$\ww{v}{i+s}$. By the definition of the shifts,
$\ell+t_\ell\equiv i+T-1\pmod{k}$.
Since $P$ is internally stable, the pair
$\{\mm{v}{i},\ww{v}{i+s}\}$ does not block $P$. As $s<t_i$,
\Cref{lem:blockcrit} therefore gives $t_\ell\ge s=T-1$. Since
$t_\ell\le T$, we have $t_\ell\in\{T-1,T\}$.
If $t_\ell=T-1$, then
$\ell+(T-1)\equiv i+(T-1)\pmod{k}$, so $\ell=i$, contradicting
$t_i=T$. Hence $t_\ell=T$. The same congruence now gives
$\ell\equiv i-1\pmod{k}$, and therefore $t_{i-1}=T$.
\end{claimproof}

Starting from an index $i$ with $t_i=T$ and applying
Claim~\ref{cl:shift} repeatedly, we obtain
$t_i=t_{i-1}=\cdots=t_{i-(k-1)}=T$. These are all $k$ indices, so
$P=M^T_v$.
\end{proof}

\restatestmt{rstlemcontained}{lem:contained}

\begin{proof}
Consider a vertex $v$ in $G$ and omit the vertex index throughout this proof.

\noindent\textbf{Step 1: no agent of the gadget is low.}
Every gadget agent is the first choice of another gadget agent: $w_j$ is the
first choice of $m_j$, and $m_i$ is the first choice of $w_{i-1}$, with indices
taken modulo $k$. In particular, $w_0$ is the first choice of $m_0$, and $m_0$
is the first choice of $w_{k-1}$. Since no neighbour block occurs before an
agent's first gadget choice, \Cref{lem:first} implies that no agent of the
gadget is low. Thus every gadget agent is matched to an agent on its original
list.

\noindent\textbf{Step 2: the ports cannot leave the gadget.}
For $i,j\ge1$, the original lists of $m_i$ and $w_j$ contain only agents of
the same gadget. Hence, by Step~1, only the ports $m_0$ and $w_0$ can possibly
be matched outside the gadget, and if they do so, they must be matched along
coupling edges. We say that such a port \emph{leaves} the gadget.

If neither port leaves, then every agent is matched within the gadget, as
required. If exactly one port leaves, then the remaining $2k-1$ agents would
have to be matched among themselves, which is not possible since $2k-1$ is odd.
It remains to rule out the case where both ports leave.
Suppose therefore that both $m_0$ and $w_0$ leave. Then
$m_1,\ldots,m_{k-1}$ and $w_1,\ldots,w_{k-1}$ must be matched among themselves.

\begin{claim}\label{cl:port}
For every $j$ with $1\le j\le k-2$, we have
$M(w_j)\notin\{m_1,\ldots,m_j\}$.
\end{claim}

\begin{claimproof}
Suppose, for contradiction, that $M(w_j)=m_\ell$ for some
$1\le\ell\le j$. Since $j\le k-2$, the agent $w_j$ occurs above the
$m$-block on the preference list of $m_0$. Thus, $m_0$ prefers $w_j$ to its partner
outside the gadget.
On the other hand, by \Cref{lem:shift}, $w_j$ ranks $m_0=m_{j-j}$ in
position $k-1-j$, whereas $m_\ell=m_{j-(j-\ell)}$ is in position
$k-1-j+\ell$. Hence $w_j$ prefers $m_0$ to $m_\ell$. Therefore
$\{m_0,w_j\}$ blocks $M$, a contradiction.
\end{claimproof}

The claim forces $w_{k-2}$ to be matched to $m_{k-1}$, then $w_{k-3}$ to
$m_{k-2}$, and so on. Hence
$M(w_j)=m_{j+1}$ for $1\le j\le k-2$, and consequently
$M(w_{k-1})=m_1$. Since $k\ge3$, the index $j=1$ lies in this range, and
hence $M(m_2)=w_1$; moreover, $m_2$ is not the port $m_0$, so it is one of
$m_1,\ldots,m_{k-1}$. This is the only place where the proof uses $k\ge3$, and
this assumption cannot be dropped: for $k=2$ and $G=K_2$, the two coupling
edges together with the pair $\{m_1,w_1\}$ of each gadget form a stable matching
of $I_2(K_2)$. The one-port case is treated in
Appendix~\ref{app:variant}.
Now consider the pair $\{m_2,w_0\}$. By \Cref{lem:shift}, $m_2$ ranks
$w_0=w_{2+(k-2)}$ in position $k-2$ and his partner
$w_1=w_{2+(k-1)}$ in position $k-1$. Thus $m_2$ prefers $w_0$ to his
partner. Since $w_0$ has left the gadget, it prefers every one of
$m_1,\ldots,m_{k-1}$ to its partner outside the gadget. In particular,
$w_0$ prefers $m_2$ to its partner. Hence $\{m_2,w_0\}$ blocks $M$, a
contradiction.

Therefore neither port can leave the gadget. Thus every agent is matched to an
agent of its own gadget, and $M$ contains neither a coupling edge nor a tail
pair.
\end{proof}
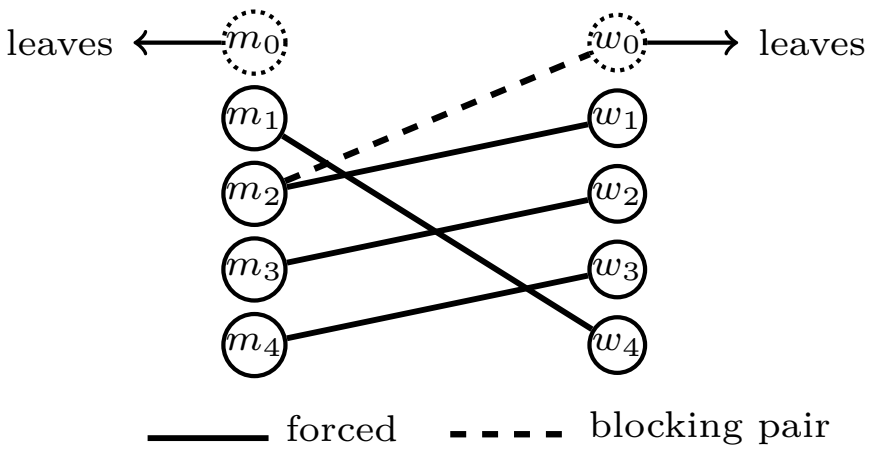
\begin{figure}[ht]
\centering
\begin{tikzpicture}[scale=0.5,font=\scriptsize,
  ag/.style={circle,draw,thick,minimum size=2.5mm,inner sep=0pt},
  port/.style={circle,draw,thick,densely dotted,minimum size=2.5mm,inner sep=0pt},
  forced/.style={line width=1.1pt},
  blk/.style={line width=1.2pt,dashed}]

\node[port] (m0) at (0,4)   {$m_0$};
\node[ag]   (m1) at (0,3)   {$m_1$};
\node[ag]   (m2) at (0,2)   {$m_2$};
\node[ag]   (m3) at (0,1)   {$m_3$};
\node[ag]   (m4) at (0,0)   {$m_4$};

\node[port] (w0) at (4.8,4) {$w_0$};
\node[ag]   (w1) at (4.8,3) {$w_1$};
\node[ag]   (w2) at (4.8,2) {$w_2$};
\node[ag]   (w3) at (4.8,1) {$w_3$};
\node[ag]   (w4) at (4.8,0) {$w_4$};

\draw[thick,->] (m0)--++(-1.6,0) node[left]{leaves};
\draw[thick,->] (w0)--++(1.6,0) node[right]{leaves};

\draw[forced] (w1)--(m2);
\draw[forced] (w2)--(m3);
\draw[forced] (w3)--(m4);
\draw[forced] (w4)--(m1);
\draw[blk] (m2)--(w0);

\node[anchor=west] at (-1.7,-1.1)
  {\tikz\draw[line width=1.1pt](0,0)--(8mm,0);\ forced};

\node[anchor=west] at (2.3,-1.1)
  {\tikz\draw[line width=1.2pt,dashed](0,0)--(8mm,0);\ blocking pair};

\end{tikzpicture}

\caption{The contradiction in the proof of \Cref{lem:contained}, shown for $k=5$.
If both ports leave the gadget, \Cref{cl:port} forces
$M(w_j)=m_{j+1}$ for $1\le j\le k-2$ and hence $M(w_{k-1})=m_1$.
The dashed edge $\{m_2,w_0\}$ is then a blocking pair: $m_2$ prefers
$w_0$ to his partner $w_1$, while $w_0$ prefers $m_2$ to her partner
outside the gadget.}
\label{fig:case3}
\end{figure}

\restatestmt{rstlemlatinforce}{lem:latinforce}

\begin{proof}
By \Cref{lem:contained}, all agents of $v$ are matched within their own gadget.
Let $M_v$ denote the restriction of $M$ to the gadget of $v$, that is, the set
of pairs of $M$ whose two endpoints belong to the gadget. Since men rank only
women and women rank only men within the gadget, $M_v$ is a perfect matching
between its men and women.

Moreover, a pair of agents in the gadget blocks $M$ if and only if it blocks
$M_v$. Their partners are the same in both matchings, and the neighbour blocks
and tails do not change the relative order of agents within the gadget. Thus
$M_v$ is internally stable. By \Cref{lem:latin}, $M_v$ is one of the states
$M_v^0,\dots,M_v^{k-1}$.
\end{proof}

\restatestmt{rstlemlatinchar}{lem:latinchar}

\begin{proof}
By \Cref{lem:latinforce}, every stable matching is of the form $M_\sigma$, so we
only have to determine when $M_\sigma$ is stable. Note that $M_\sigma$ is a
perfect matching in which every agent is matched inside its own gadget. An
acceptable pair not in $M_\sigma$ is of one of the following four types.

\emph{(1) A man and a woman of the same gadget.}
Such a pair does not block, by \Cref{lem:latin} and the argument in the proof of
\Cref{lem:latinforce}.

\emph{(2) A tail pair $\{x,y\}$ with $y\in T(x)$.}
This occurs only in $I^{\mathrm{c}}_k(G)$. Since $M_\sigma(x)\in O(x)$, agent
$x$ prefers $M_\sigma(x)$ to $y$, so the pair does not block.

\emph{(3) An $m$-coupling edge $\{\mm{u}{0},\mm{v}{0}\}$.}
By \Cref{lem:hunger}, $\mm{v}{0}$ prefers $\mm{u}{0}$ to its partner if and only
if $\sigma(v)=k-1$, and symmetrically for $\mm{u}{0}$. Thus the edge blocks if
and only if $\sigma(u)=\sigma(v)=k-1$.

\emph{(4) A $w$-coupling edge $\{\ww{u}{0},\ww{v}{0}\}$.}
By \Cref{lem:hunger}, $\ww{v}{0}$ prefers $\ww{u}{0}$ to its partner if and only if
$\sigma(v)=0$, and the same holds for $\ww{u}{0}$. Thus the edge blocks if and only if
$\sigma(u)=\sigma(v)=0$.

Thus $M_\sigma$ is stable exactly when $\sigma^{-1}(0)$ and
$\sigma^{-1}(k-1)$ are independent sets of $G$.

For the second statement, consider a gadget of a vertex $v$. Since different
gadgets have disjoint sets of agents, the only pairs that $M_\sigma$ and
$M_\tau$ can have in common are pairs within the same gadget. Thus
$M_\sigma\cap M_\tau
=
\bigcup_{v\in V}\left(M^{\sigma(v)}_v\cap M^{\tau(v)}_v\right)$.
If $\sigma(v)=\tau(v)$, the two matchings use the same state in gadget $v$,
so they share all $k$ pairs of that state. If $\sigma(v)\ne\tau(v)$, the two
states are edge-disjoint, so they share no pair. Hence $M_\sigma$ and
$M_\tau$ are edge-disjoint exactly when $\sigma(v)\ne\tau(v)$ for every
$v\in V$.
\end{proof}

\section{Omitted proofs from Section~\ref{sec:hardness}}\label{app:hardness}

\restatestmt{rstlemlabels}{lem:labels}

\begin{proof}
Let $v\in V$. Since the values
$\sigma_1(v),\dots,\sigma_c(v)$ are pairwise distinct, at most one of them
can be $0$, and at most one can be $c$. Thus $a(v)$ and $b(v)$ are well
defined, and if both are in $[c]$, they must be different. Moreover, the
$c$ maps use $c$ distinct values from the $c+1$ states
$\{0,\dots,c\}$, so exactly one state is missing. Since $0$ and $c$ are
different states, they cannot both be missing. Hence $a(v)$ and $b(v)$ are
not both $\blk$.

For the converse, let $v$ be a vertex of $G$. If $a(v)\neq\blk$, set
$\sigma_{a(v)}(v)=0$, and if $b(v)\neq\blk$, set $\sigma_{b(v)}(v)=c$. If both
labels lie in $[c]$, then $a(v)\neq b(v)$ by assumption, so the values $0$ and
$c$ are assigned to two different maps. Hence at most two of the maps
$\sigma_1,\dots,\sigma_c$ have been assigned a value at $v$, and these values
are distinct. Since at most one of $a(v)$ and $b(v)$ is $\blk$, at least one map
has been assigned a value at $v$, so at most $c-1$ maps remain. We assign to the
remaining maps pairwise distinct values at $v$ from the set $\{1,\dots,c-1\}$,
which has $c-1$ elements. None of these values is $0$ or $c$, so
$\sigma_r(v)=0$ holds exactly when $r=a(v)$, and $\sigma_r(v)=c$ holds exactly
when $r=b(v)$; that is, the maps induce the given labels at $v$. Doing this
independently at each vertex gives the required maps.
\end{proof}

\section{Omitted proofs from Section~\ref{sec:consequences}}\label{app:consequences}

\restatestmt{rstcorties}{cor:ties}

\begin{proof}
The instances constructed in \Cref{thm:main2} have strict preference lists.
Hence they are also instances with ties, with every tie class having size one.
Let $M$ be a matching and let $\{x,y\}\notin M$ be an acceptable pair. Then
$M(x)\neq y$ and $M(y)\neq x$. Since the preference lists are strict, no agent
ranks two distinct agents equally; moreover, every acceptable agent is strictly
preferred to $\bot$. Hence
$y\succeq_x M(x)$ if and only if $y\succ_x M(x)$, and
$x\succeq_y M(y)$ if and only if $x\succ_y M(y)$, also when $x$ or $y$ is
unmatched.

Consequently, all three blocking conditions reduce to
$y\succ_x M(x)$ and $x\succ_y M(y)$. Hence weak, strong, and
super-stability coincide with ordinary stability on these instances. In
particular, the instances $I_{c+1}(G)$ and $I^{\mathrm{c}}_{c+1}(G)$ constructed
in \Cref{thm:main2} have exactly the same stable matchings under all three
notions. The NP-hardness for every fixed $c\ge2$ therefore follows from
\Cref{thm:main2}.

Membership in NP follows as in \Cref{lem:np}, since for each of the three
stability notions the absence of a blocking pair can be verified in polynomial
time. The claims for $c=1$ follow from~\cite{IrvingManlove02,Scott05,Kunysz16,Ronn90}.
\end{proof}

\restatestmt{rstcorbounded}{cor:bounded}

\begin{proof}
Apply \Cref{thm:main2} to graphs of maximum degree at most $\delta_{2c}$,
for which \COL{2c} is NP-complete~\cite{EWHK98}, as shown in
\Cref{sec:prelim}. Consider the
instance $I_{c+1}(G)$ produced by the reduction. Each port has its
$c+1$ gadget agents together with at most $\delta_{2c}$ coupling
neighbours, and hence its list has length at most
$(c+1)+\delta_{2c}
=3c+\lceil\sqrt{2c}\,\rceil.$
Every other agent has a list of length $c+1$, which is no larger than
this bound. Thus
$\Delta(I)\le3c+\lceil\sqrt{2c}\,\rceil$, and NP-hardness follows from
\Cref{thm:main2}. Membership in NP follows from \Cref{lem:np}.
\end{proof}

\restatestmt{rstcorapx}{cor:apx}

\begin{proof}
Let $G=(V,E)$ be a graph with $V\neq\emptyset$, and let $I$ be one of the
instances $I_3(G)$ and $I^{\mathrm{c}}_3(G)$ constructed in \Cref{thm:main2} for
$c=2$. These instances always admit a stable matching: the constant state map
$\sigma\equiv1$ satisfies $\sigma^{-1}(0)=\sigma^{-1}(2)=\emptyset$, and hence
$M_\sigma$ is stable by \Cref{lem:latinchar}. Thus $\OPT(I)\ge1$. By
\Cref{thm:main2}, $\OPT(I)\ge2$ if and only if $G$ is $4$-colourable. Since
\COL{4} is NP-complete, distinguishing $\OPT(I)=1$ from $\OPT(I)\ge2$ is
NP-hard.

For the second statement, we first show that $\OPT(I)=3$ whenever $G$ is
$3$-colourable. Let $\chi:V\to[3]$ be a proper colouring. For $r\in[3]$ and
$v\in V$, let $\sigma_r(v)=0$ if $r=\chi(v)$, let $\sigma_r(v)=2$ if
$r\equiv\chi(v)+1\pmod 3$, and let $\sigma_r(v)=1$ otherwise. At every vertex,
the values $\sigma_1(v),\sigma_2(v),\sigma_3(v)$ are $0$, $1$ and $2$ in some
order, so the three maps are pairwise distinct at every vertex. Moreover,
$\sigma_r^{-1}(0)=\chi^{-1}(r)$, and $\sigma_r^{-1}(2)=\chi^{-1}(r')$ for the
colour $r'\in[3]$ with $r'\equiv r-1\pmod 3$; both are independent sets. By
\Cref{lem:latinchar}, $M_{\sigma_1},M_{\sigma_2},M_{\sigma_3}$ are three
pairwise edge-disjoint stable matchings, which are distinct since
$V\neq\emptyset$. By the same lemma, pairwise edge-disjoint stable matchings
correspond to maps that take pairwise distinct values in $\{0,1,2\}$ at every
vertex, so there are at most three of them. Hence $\OPT(I)=3$. In particular,
$\OPT(I)=3$ also for $G=K_3$: every stable matching puts each gadget in one of
only three states, so among any four stable matchings, two use the same state at
some vertex and therefore share a pair.

Now suppose that a polynomial-time algorithm with approximation ratio $\alpha<3$
exists, and let $G$ be a $3$-colourable graph with at least one vertex. On
$I_3(G)$, the algorithm outputs at least $\OPT(I_3(G))/\alpha=3/\alpha>1$, and
hence at least two, pairwise edge-disjoint stable matchings. The proof of
\Cref{lem:matchings_to_color} turns any two of them into a proper
$4$-colouring of $G$ in polynomial time: it reads off the state of every gadget
in both matchings and computes the labels of \Cref{lem:labels}. Thus we could
find a $4$-colouring of every $3$-colourable graph in polynomial time, which is
NP-hard~\cite{KhannaLinialSafra00}. The same argument applies to
$I^{\mathrm{c}}_3(G)$. Hence no such algorithm exists unless
$\mathrm{P}=\mathrm{NP}$.
\end{proof}

\restatestmt{rstcorxp}{cor:xp}

\begin{proof}
Suppose that \MDS{SRI} admitted an algorithm with running time
$|I|^{f(c)}$ for some computable function $f$. For the fixed value $c=2$,
this would give a polynomial-time algorithm with running time
$|I|^{f(2)}$ for $2$-\MDS{SRI}, contradicting \Cref{thm:main2} unless
$\mathrm{P}=\mathrm{NP}$. The same argument applies to \MDS{SRP}.
Therefore neither problem belongs to XP when parameterised by $c$.
Since every fixed-parameter tractable algorithm is, in particular, an XP
algorithm, neither problem is fixed-parameter tractable with respect to $c$.
\end{proof}

\section{\texorpdfstring{Why one port does not suffice for $c=2$}{Why one port does not suffice for c = 2}}\label{app:variant}

For $k\ge2$, let $J_k(G)$ be the SRI instance defined by the same lists as
$I_k(G)$ in \Cref{subsec:construction}, except that the neighbour block is
deleted from the list of $\ww{v}{0}$ for every $v\in V$. Thus, $\mm{v}{0}$ is the
only port of $v$, and there are no $w$-coupling edges. We show that this simpler
construction does not give hardness for $c=2$.

\begin{lemma}\label{lem:oneport}
Let $k\ge2$. The stable matchings of $J_k(G)$ are exactly the matchings
$M_\sigma$ such that $\sigma^{-1}(k-1)$ is an independent set of $G$. Moreover,
$M_\sigma$ and $M_\tau$ are edge-disjoint if and only if
$\sigma(v)\neq\tau(v)$ for every $v\in V$.
\end{lemma}

\begin{proof}
Let $M$ be a stable matching of $J_k(G)$, and consider the gadget of a vertex
$v$. Every gadget agent is the first choice of another agent of the same gadget,
so by \Cref{lem:first} no gadget agent is low; in particular, every gadget agent
is matched. The port $\mm{v}{0}$ is the only agent of the gadget whose list
contains agents outside the gadget. If it were matched outside the gadget, the
remaining $2k-1$ agents would be matched among themselves, which is impossible
since $2k-1$ is odd. Hence every agent is matched inside its own gadget.

\Cref{lem:shift,lem:blockcrit,lem:latin} concern only the relative order of the
agents within a gadget, which is the same as in $I_k(G)$, and their proofs are
valid for every $k\ge2$. As in the proof of \Cref{lem:latinforce}, it follows
that $M=M_\sigma$ for some $\sigma:V\to\{0,\dots,k-1\}$.

Conversely, no pair inside a gadget blocks $M_\sigma$, so only an $m$-coupling
edge $\{\mm{u}{0},\mm{v}{0}\}$ can block it. In state $t$, the partner
$\ww{v}{t}$ of $\mm{v}{0}$ lies below the neighbour block of $\mm{v}{0}$ if and
only if $t=k-1$. Hence the edge blocks $M_\sigma$ if and only if
$\sigma(u)=\sigma(v)=k-1$, and $M_\sigma$ is stable if and only if
$\sigma^{-1}(k-1)$ is independent. The last statement holds as in
\Cref{lem:latinchar}, since it depends only on the states.
\end{proof}

\begin{proposition}\label{prop:oneport}
Let $G=(V,E)$ be a graph with $V\neq\emptyset$. If $k\ge3$, then $J_k(G)$ always
admits two edge-disjoint stable matchings. If $k=2$, then $J_2(G)$ admits two
edge-disjoint stable matchings if and only if $G$ is bipartite.
\end{proposition}

\begin{proof}
If $k\ge3$, the constant maps $\sigma\equiv0$ and $\tau\equiv1$ do not use the
state $k-1$ and differ at every vertex, so $M_\sigma$ and $M_\tau$ are
edge-disjoint stable matchings by \Cref{lem:oneport}.

Let $k=2$. If $M_\sigma$ and $M_\tau$ are edge-disjoint stable matchings, then
$\sigma$ and $\tau$ take different values in $\{0,1\}$ at every vertex. Hence
$\tau^{-1}(1)=V\setminus\sigma^{-1}(1)$. By \Cref{lem:oneport}, both
$\sigma^{-1}(1)$ and $\tau^{-1}(1)$ are independent, so $G$ is bipartite.
Conversely, if $G$ is bipartite with parts $X$ and $V\setminus X$, then the maps
$\sigma$ and $\tau$ with $\sigma^{-1}(1)=X$ and $\tau^{-1}(1)=V\setminus X$ give
two edge-disjoint stable matchings by \Cref{lem:oneport}.
\end{proof}

Since bipartiteness can be decided in polynomial time, the one-port construction
does not yield hardness for $c=2$ with any number of states. For $k=c\ge3$, on
the other hand, \Cref{lem:oneport} shows that $J_c(G)$ admits $c$ pairwise
edge-disjoint stable matchings if and only if $G$ is $c$-colourable: the colour
of $v$ is the index of the unique matching in which $v$ is in state $c-1$. For
$c=3$, this is essentially the reduction of Ganesh et al.~\cite{GaneshEtAl26}.

\section{Omitted proofs from Section~\ref{sec:algorithms}}\label{app:algorithms}

\restatestmt{rstlemoptbound}{lem:optbound}

\begin{proof}
Let $\{a,b\}$ be an acceptable pair. No stable matching can leave both $a$ and $b$ unmatched, since otherwise $\{a,b\}$ would block the matching. Thus, every stable matching contains at least one pair, and since $I$ admits a stable matching, $S\neq\emptyset$.

For the first inequality, let $M_1,\dots,M_t$ be pairwise edge-disjoint stable matchings, and let $x\in S$. By \Cref{prop:rural}, $x$ is matched in every $M_r$, and $M_r(x)\in\SP(x)$ by the definition of stable partners. The partners $M_1(x),\dots,M_t(x)$ are pairwise distinct: if $M_r(x)=M_{r'}(x)=y$ for $r\neq r'$, then the pair $\{x,y\}$ would belong to both $M_r$ and $M_{r'}$, contradicting edge-disjointness. Hence $t\le|\SP(x)|$. Taking $t=\OPT(I)$ and minimizing over $x\in S$ gives $\OPT(I)\le\min_{x\in S}|\SP(x)|$.

For the second inequality, let $m=\min_{x\in S}|\SP(x)|$. First, every stable partner of $x$ is an acceptable partner of $x$. Thus,
$|\SP(x)|\le |O(x)|\le\Delta(I)$ for every $x\in S$, and consequently
$m\le\Delta(I)$. Moreover, if $\{x,y\}$ is a stable pair, then $x$ and $y$ are both matched in some stable matching and therefore belong to $S$. Let $H$ be the graph with vertex set $S$ whose edges are the stable pairs. Every vertex $x\in S$ has degree $|\SP(x)|\ge m$ in $H$. Thus, $\tw(H)\ge m$ by \Cref{lem:degtw}. Since $H$ is a subgraph of $G_I$, we obtain $\tw(I)\ge\tw(H)\ge m$.
\end{proof}

\restatestmt{rstpropapprox}{prop:approx}

\begin{proof}
Irving's algorithm finds a stable matching in $O(n^2)$ time whenever one exists. Thus, its output
consists of one stable matching, and its approximation ratio is
$\OPT(I)/1=\OPT(I)$. If $I$ has no acceptable pair, the empty matching is the only
matching. It is stable, and since the matchings in a family are distinct, it can
occur at most once. Hence, $\OPT(I)=1$, and the output is optimal. Otherwise,
\Cref{lem:optbound} gives
$\OPT(I)\le\min\{\Delta(I),\tw(I)\}$, which yields the claimed approximation
factor.
\end{proof}

\restatestmt{rstlemstablepairs}{lem:stablepairs}

\begin{proof}
Irving's algorithm for incomplete lists~\cite{Irving85,GusfieldIrving89} decides in
time $O(n+m)$ whether a stable matching exists and, if so, returns one, say $M$. By \Cref{prop:rural}, $S(I)$ is
precisely the set of agents matched in $M$.

It remains to compute the stable pairs. Gusfield~\cite{Gusfield88} describes
the structure of all stable matchings of a Stable Roommates instance via its
rotations, including the computation of all stable pairs;
see also~\cite[Chapter~4]{GusfieldIrving89}. To keep the proof independent of
the details of that theory, we also give a direct argument that only uses
Irving's algorithm.

Fix an acceptable pair $\{x,y\}$, and let
$Z_x=\{z\in O(x):z\succ_x y\}$ and $Z_y=\{z\in O(y):z\succ_y x\}$. Let
$I_{xy}$ be the SRI instance obtained from $I$ by deleting $x$ and $y$ and, for
every $z\in Z_x$ (respectively $z\in Z_y$), deleting from the list of $z$ every
agent that $z$ ranks below $x$ (respectively below $y$); whenever $b$ is
deleted from the list of $a$, we also delete $a$ from the list of $b$, so that
acceptability stays symmetric. We claim that $\{x,y\}$ is a stable pair of $I$
if and only if $I_{xy}$ admits a stable matching and every agent of
$Z_x\cup Z_y$ belongs to $S(I_{xy})$.

Suppose first that $M$ is a stable matching of $I$ with $\{x,y\}\in M$. Every
$z\in Z_x$ is matched in $M$ to an agent it prefers to $x$, as otherwise
$\{x,z\}$ would block $M$; similarly, every $z\in Z_y$ is matched to an agent it
prefers to $y$. Hence $M'=M\setminus\{\{x,y\}\}$ uses only acceptable pairs of
$I_{xy}$ and matches every agent of $Z_x\cup Z_y$. Every acceptable pair of
$I_{xy}$ is an acceptable pair of $I$, the relative order of the remaining
agents on each list is unchanged, and every agent of $I_{xy}$ has the same
partner in $M'$ as in $M$. Thus a pair blocking $M'$ in $I_{xy}$ would block
$M$ in $I$, so $M'$ is stable in $I_{xy}$.

Conversely, let $M'$ be a stable matching of $I_{xy}$. By \Cref{prop:rural},
$M'$ matches every agent of $Z_x\cup Z_y$, and by the construction of $I_{xy}$
every $z\in Z_x$ is matched to an agent it prefers to $x$, and every $z\in Z_y$
to an agent it prefers to $y$. Let $M=M'\cup\{\{x,y\}\}$; we show that no
acceptable pair of $I$ outside $M$ blocks $M$. For a pair $\{x,z\}$ with
$z\neq y$: if $z\succ_x y$, then $z\in Z_x$ prefers its partner to $x$, and
otherwise $x$ prefers $y$ to $z$. Pairs $\{y,z\}$ are handled in the same way.
Now let $a,b\notin\{x,y\}$. If $\{a,b\}$ is acceptable in $I_{xy}$, it does not
block $M'$ and hence does not block $M$. Otherwise, by construction one of the
two agents, say $a$, lies in $Z_x$ and ranks $b$ below $x$, or lies in $Z_y$
and ranks $b$ below $y$. In the first case $a$ is matched to an agent it
prefers to $x$, and hence to $b$; the second case is symmetric. So $\{a,b\}$
does not block $M$, and $M$ is a stable matching of $I$ containing $\{x,y\}$.

Thus all stable pairs are found by $O(m)$ runs of Irving's algorithm, in time
$O(m(n+m))$, and the assignment $D_{\SP}$ is obtained directly from them. Only
polynomial time is needed below, and it enters the running times of
\Cref{thm:sp,cor:tw} only as an additive term.
\end{proof}

\section{The dynamic program of Section~\ref{sec:dp} in detail}\label{app:dp}
 
\subparagraph*{Nice tree decompositions.}
 A
\emph{nice tree decomposition} (with introduce-edge nodes) of a graph $G$ is a tree
decomposition $(T,\{X_t\})$ in which $T$ is rooted, the bags of the root and of all
leaves are empty, and every other node $t$ is of one of the following types~\cite[Chapter~7]{CyganEtAl15}:
\begin{itemize}
  \item an \emph{introduce-vertex node}, which has one child $t'$ and satisfies
        $X_t=X_{t'}\cup\{x\}$ for a vertex $x\notin X_{t'}$;
  \item an \emph{introduce-edge node}, which has one child $t'$ with
        $X_t=X_{t'}$ and is labelled with an edge $\{x,y\}$ of $G$ with
        $x,y\in X_t$;
  \item a \emph{forget node}, which has one child $t'$ and satisfies
        $X_t=X_{t'}\setminus\{z\}$ for a vertex $z\in X_{t'}$;
  \item a \emph{join node}, which has two children $t_1,t_2$ with
        $X_t=X_{t_1}=X_{t_2}$.
\end{itemize}
Moreover, every edge of $G$ is the label of exactly one introduce-edge node.
Given a tree decomposition of width $w$ with $N$ nodes of an $n$-vertex graph, a nice
tree decomposition of width $w$ with $O(wn)$ nodes and \emph{without}
introduce-edge nodes can be computed in time
$O(w^2\cdot\max\{N,n\})$~\cite[Lemma~7.4]{CyganEtAl15}. We then insert the
introduce-edge nodes as follows. For an edge $\{u,v\}$, the nodes whose bags
contain both $u$ and $v$ form a non-empty subtree, by properties~(ii)
and~(iii); let $s$ be its node closest to the root. Since the root bag is empty,
$s$ has a parent $p$, and $X_p$ does not contain both $u$ and $v$. Hence $p$ is
neither a join node nor an introduce-vertex node, whose bags contain the bag of
each child, so $p$ is a forget node that removes $u$ or $v$. We insert, between $s$
and $p$, a path of nodes with bag $X_s$, one labelled with each edge assigned to
$s$ in this way. The resulting decomposition is nice, has the same width, and
labels every edge with exactly one introduce-edge node. These nodes, one for each
edge, contribute at most $wn$ nodes, since a graph of treewidth at most $w$ has at
most $wn$ edges (\Cref{lem:degtw}), so the decomposition still
has $O(wn)$ nodes.
 
For a node $t$, let $V_t$ be the union of the bags in the subtree rooted at $t$, and
let $E_t$ be the set of edges labelling introduce-edge nodes in that subtree. We use
the standard facts that, at a join node $t$ with children $t_1,t_2$, we have
$V_{t_1}\cap V_{t_2}=X_t$ and
$E_t=E_{t_1}\,\dot\cup\,E_{t_2}$, and that, at an introduce-vertex node, the new
vertex $x$ does not lie in $V_{t'}$ and is incident to no edge of $E_t$.
 
\begin{observation}\label{obs:forget}
Let $t$ be a node and let $v\in V_t\setminus X_t$. Then every edge of $G$ incident
to $v$ lies in $E_t$. In particular, when a forget node removes $v$ from the bag,
all edges incident to $v$ have already been introduced.
\end{observation}
 
\begin{proof}
Let $T_v$ be the set of nodes whose bags contain $v$; by property~(iii) of tree
decompositions it induces a connected subtree of $T$. Since $v\in V_t$, some node of
$T_v$ lies in the subtree rooted at $t$, and since $v\notin X_t$, the node $t$
itself does not belong to $T_v$. Hence $T_v$ is contained entirely in the subtree
rooted at $t$. Now let $\{v,u\}$ be an edge of $G$. It labels an introduce-edge node
whose bag contains both $v$ and $u$; this node belongs to $T_v$ and therefore lies in
the subtree rooted at $t$. Thus $\{v,u\}\in E_t$.
\end{proof}
 
\subparagraph*{Profiles, configurations and the matchings they define.}
Consider an SRI instance $I$, an integer $c\ge1$, a faithful domain assignment $D$, and a
nice tree decomposition of $G_I$. To avoid confusion with the states of the gadgets
in \Cref{sec:gadget}, we call the objects maintained by the dynamic program
\emph{profiles}.  A \emph{profile} at a node $t$ is a map $\rho$ that assigns, for each
$x\in X_t$ and $j\in[c]$, a value $\rho_j(x)\in D(x)$. Thus, $\rho_j(x)$ records
the position of the partner of $x$ in the $j$th matching, or $\bot$ if $x$ is
unmatched. A \emph{configuration} at $t$ is defined similarly, but on all of $V_t$.
It \emph{extends} $\rho$ if it agrees with $\rho$ on $X_t$. For a configuration
$\hat\rho$ and $j\in[c]$, let
\[
  M_j(\hat\rho)=\bigl\{\{x,y\}\in E_t :
  \hat\rho_j(x)=\pos_x(y)\text{ and }
  \hat\rho_j(y)=\pos_y(x)\bigr\}.
\]
Each $M_j(\hat\rho)$ is a matching: if an edge of $M_j(\hat\rho)$ is incident with
$x$, its other endpoint is uniquely determined as $x[\hat\rho_j(x)]$.
 
\subparagraph*{The invariant.}
A configuration $\hat\rho$ is called  \emph{valid} if it satisfies the following
conditions.
\begin{enumerate}[label=(\roman*)]
  \item \emph{Consistency.} For every $\{x,y\}\in E_t$ and every
        $j\in[c]$, $\hat\rho_j(x)=\pos_x(y)$ if and only if
        $\hat\rho_j(y)=\pos_y(x)$.
  \item \emph{Realisation.} For every $x\in V_t\setminus X_t$ and
        every $j$ with $\hat\rho_j(x)\neq\bot$,
        $\{x,x[\hat\rho_j(x)]\}\in E_t$.
  \item \emph{Disjointness.} The matchings
        $M_1(\hat\rho),\ldots,M_c(\hat\rho)$ are pairwise edge-disjoint.
  \item \emph{Stability.} For every $j\in[c]$, no pair in $E_t$
        blocks $M_j(\hat\rho)$, where the partner of an agent $a$ is
        $a[\hat\rho_j(a)]$, or none if $\hat\rho_j(a)=\bot$.
\end{enumerate}
A profile $\rho$ at $t$ is \emph{feasible} if it extends to a valid configuration
at $t$. Condition~(ii) is imposed only on vertices that have left the bag: a
vertex still in $X_t$ may have the edge to its recorded partner introduced later.
 
\subparagraph*{The algorithm.}
Algorithm~\ref{alg:dp} first handles three simple cases, converts the given tree
decomposition into a nice one, and then computes, bottom-up, the set
$F_t$ of feasible profiles for every node $t$. For an introduce-edge node with $e=\{x,y\}$, where
$i=\pos_x(y)$ and $i'=\pos_y(x)$, the three checks are:
\begin{description}
  \item[\normalfont(C1)] For every $j\in[c]$,
        $\rho_j(x)=i$ if and only if $\rho_j(y)=i'$.
  \item[\normalfont(C2)] $\rho_j(x)=i$ holds for at most one $j\in[c]$.
  \item[\normalfont(C3)] For every $j\in[c]$, $\rho_j(x)\in\{1,\dots,i\}$ or
        $\rho_j(y)\in\{1,\dots,i'\}$.
\end{description}
 
Check (C1) is condition (i) for the edge $e$. Check (C2) ensures that $e$ belongs
to at most one of the matchings. Finally, (C3) ensures that $e$ blocks none of them:
$x$ prefers $y$ to its recorded partner exactly when
$\rho_j(x)=\bot$ or $\rho_j(x)>i$, that is, when $\rho_j(x)\notin\{1,\dots,i\}$,
and similarly for $y$. In particular, if $e$ belongs to $M_j$, then
$\rho_j(x)=i$, so (C3) holds for this $j$.
\subparagraph*{An overview of the correctness of Algorithm~\ref{alg:dp}.}
The correctness argument has two parts. First, \Cref{lem:dptrans} shows, by considering
each node type, that $F_t$ is exactly the set of profiles that extend to a valid
configuration of the subtree rooted at $t$. Second, \Cref{lem:dproot} shows that at the
root, valid configurations correspond exactly to families of $c$ pairwise edge-disjoint
stable matchings. Faithfulness of $D$ ensures that every such family is representable.
\begin{algorithm}[!t]
\footnotesize\caption{Deciding whether $I$ admits $c$ pairwise edge-disjoint stable matchings}
\label{alg:dp}
\begin{algorithmic}[1]
\State \textbf{Input:} An SRI instance $I$, an integer $c\ge1$, a faithful domain
assignment $D$, and a tree decomposition of $G_I$ of width $w$.
\State \textbf{Output:} Whether $I$ admits $c$ pairwise distinct, pairwise
edge-disjoint stable matchings.
 
\If{$I$ has no acceptable pair}\label{step:noedge}
    \State \Return \textsc{yes} if $c=1$, and \textsc{no} otherwise.
\EndIf
 
\State \label{step:irving}Run Irving's algorithm on $I$.
\If{$I$ admits no stable matching}
    \State \Return \textsc{no}.
\EndIf
 
\If{$c>\min\{\Delta(I),w\}$, or $D=D_{\SP}$ and $c>\min_{x\in S(I)}|\SP(x)|$}
    \State \label{step:bound}\Return \textsc{no}.
\EndIf
 
\State \label{step:nice}Convert the tree decomposition into a nice tree
decomposition with introduce-edge nodes of width $w$.
\For{each node $t$ in bottom-up order}
    \State \label{step:dp}Compute the set $F_t$ of feasible profiles as follows.
    \If{$t$ is a leaf}
        \State $F_t\gets\{\emptyset\}$.
    \ElsIf{$t$ is an introduce-vertex node introducing $x$}
        \State $F_t\gets
        \{\rho:\rho|_{X_{t'}}\in F_{t'}\text{ and }
        \rho_j(x)\in D(x)\text{ for all }j\in[c]\}$.
    \ElsIf{$t$ is an introduce-edge node introducing $e=\{x,y\}$}
        \State $i\gets\pos_x(y)$ and $i'\gets\pos_y(x)$.
        \State $F_t\gets\{\rho\in F_{t'}:
        \text{(C1), (C2), and (C3) hold}\}$.
    \ElsIf{$t$ is a forget node forgetting $z$}
        \State $F_t\gets\{\rho:
        \text{some extension of $\rho$ by values for $z$ belongs to }F_{t'}\}$.
    \ElsIf{$t$ is a join node with children $t_1,t_2$}
        \State $F_t\gets F_{t_1}\cap F_{t_2}$.
    \EndIf
\EndFor
 
\State \Return \textsc{yes} if $\emptyset\in F_{t_{\mathrm{root}}}$, and
\textsc{no} otherwise.
\end{algorithmic}
\end{algorithm}

\begin{lemma}\label{lem:dptrans}
At every node $t$, the set $F_t$ computed in Step~\ref{step:dp} is exactly the set
of feasible profiles of $t$.
\end{lemma}
 
\begin{proof}
We prove the claim bottom-up, considering the five types of nodes in turn and assuming that it holds for the children.
 
\emph{Leaf $t$.} Here $X_t=V_t=\emptyset$ and $E_t=\emptyset$, so the unique
(empty) configuration is valid, and the unique profile is feasible.
 
\emph{Introduce vertex $x$, child $t'$.} We have
$V_t=V_{t'}\,\dot\cup\,\{x\}$, $E_t=E_{t'}$ and
$V_t\setminus X_t=V_{t'}\setminus X_{t'}$. Since $x$ is incident to no edge of
$E_t$, conditions (i)--(iv) for a configuration of $t$ hold if and only if
they hold for its restriction to $V_{t'}$, regardless of the values assigned to
$x$. Hence a profile of $t$ is feasible if and only if its restriction to
$X_{t'}$ is feasible at $t'$.
 
\emph{Introduce edge $e=\{x,y\}$, child $t'$.} Here
$V_t=V_{t'}$, $X_t=X_{t'}$ and
$E_t=E_{t'}\,\dot\cup\,\{e\}$, so configurations of $t$ and $t'$ are the same
objects. Condition (ii) is the same at $t$ and at $t'$, because
$V_t\setminus X_t=V_{t'}\setminus X_{t'}$ contains neither $x$ nor $y$. Conditions
(i), (iii) and (iv) at $t$ are the corresponding conditions at $t'$ together with
the additional requirements concerning $e$, namely (i) for $e$, that $e$ lies in
at most one of the matchings, and that $e$ blocks none of them. These are exactly the checks (C1)--(C3), and they depend only on the
values at $x,y\in X_t$. Adding the edge $e$ to $E_t$ also cannot destroy (iii) or
(iv) for other pairs: each $M_j(\hat\rho)$ can only gain the edge $e$, and an
agent's recorded partner, which is what (iv) refers to, does not depend on $E_t$. Hence a profile is feasible at $t$ if and only if it is
feasible at $t'$ and passes (C1)--(C3).
 
\emph{Forget $z$, child $t'$.} Here $V_t=V_{t'}$, $E_t=E_{t'}$ and
$X_t=X_{t'}\setminus\{z\}$, so configurations again coincide, and (ii) is the only
condition that changes: at $t$ it is additionally required for $z$. Let
$\hat\rho$ be valid at $t'$ and let $j$ be such that $\hat\rho_j(z)=r\neq\bot$. Since
$z\in V_t\setminus X_t$, Observation~\ref{obs:forget} implies that every edge
incident to $z$ lies in $E_t$. In particular,
$\{z,z[r]\}\in E_t$, which gives (ii) for $z$. Consequently, a profile $\rho$ of $t$
is feasible if and only if some extension of $\rho$ by values for $z$ is feasible at
$t'$, which is what the algorithm computes. Note that Condition (i) for the edge
$\{z,z[r]\}$ moreover gives
$\hat\rho_j(z[r])=\pos_{z[r]}(z)$, so that
$\{z,z[r]\}\in M_j(\hat\rho)$: the recorded partner of $z$ is reciprocated.
 
\emph{Join $t$ with children $t_1,t_2$.} Here
$X_t=X_{t_1}=X_{t_2}$,
$V_{t_1}\cap V_{t_2}=X_t$ and
$E_t=E_{t_1}\,\dot\cup\,E_{t_2}$. Given valid
configurations $\hat\rho_1$ of $t_1$ and $\hat\rho_2$ of $t_2$ that agree on
$X_t$, let $\hat\rho$ be their union; it is well defined because
$V_{t_1}\cap V_{t_2}=X_t$. For $i=1,2$, both endpoints of every edge of
$E_{t_i}$ lie in $V_{t_i}$, so
$M_j(\hat\rho)\cap E_{t_i}=M_j(\hat\rho_i)$ and
$M_j(\hat\rho)=M_j(\hat\rho_1)\,\dot\cup\,M_j(\hat\rho_2)$. Conditions (i) and
(iv) hold for every edge of $E_t$, because each such edge lies in one $E_{t_i}$
and the condition held there (the recorded partners are the same in $\hat\rho$
and in $\hat\rho_i$). Condition (iii) holds because an edge belonging to two of
the matchings would lie in a single $E_{t_i}$. Condition (ii) holds because a
vertex of $V_t\setminus X_t$ lies in exactly one of the sets
$V_{t_i}\setminus X_t$.
 
Conversely, let $\hat\rho$ be valid at $t$, and for $i=1,2$ let $\hat\rho_i$ be
its restriction to $V_{t_i}$; the two restrictions agree on $X_t$. Conditions
(i), (iii) and (iv) for $\hat\rho_i$ are special cases of the same conditions
for $\hat\rho$, since $E_{t_i}\subseteq E_t$,
$M_j(\hat\rho_i)=M_j(\hat\rho)\cap E_{t_i}$, and the recorded partners agree.
For (ii), let $x\in V_{t_i}\setminus X_t$ and $\hat\rho_j(x)=r\neq\bot$. By (ii)
for $\hat\rho$, the edge $\{x,x[r]\}$ lies in $E_t=E_{t_1}\,\dot\cup\,E_{t_2}$.
It does not lie in $E_{t_{3-i}}$, because both endpoints of every edge of
$E_{t_{3-i}}$ lie in $V_{t_{3-i}}$, whereas $x\notin V_{t_{3-i}}$ since
$V_{t_1}\cap V_{t_2}=X_t$. Hence $\{x,x[r]\}\in E_{t_i}$, and $\hat\rho_i$ is
valid at $t_i$. Hence a profile is
feasible at $t$ if and only if it is feasible at both children. No agent can be
matched on both sides: if $x\in X_t$ has $\rho_j(x)=r\neq\bot$, the only pair of
$M_j(\hat\rho)$ that can contain $x$ is $\{x,x[r]\}$, which lies in exactly one
of $E_{t_1},E_{t_2}$.
\end{proof}
 
\begin{lemma}\label{lem:dproot}
Suppose that Steps~\ref{step:noedge}--\ref{step:bound} do not answer. Then the empty
profile of the root is feasible if and only if $I$ admits $c$ pairwise distinct,
pairwise edge-disjoint stable matchings.
\end{lemma}
 
\begin{proof}
At the root, $X_{t_{\mathrm{root}}}=\emptyset$, $V_{t_{\mathrm{root}}}$ is the set of
all agents, and $E_{t_{\mathrm{root}}}$ is the set of all acceptable pairs.
 
Let $\hat\rho$ be a valid configuration of the root, and fix $j\in[c]$. If
$\hat\rho_j(x)=r\neq\bot$, then $\{x,x[r]\}$ is an acceptable pair by (ii), and by
(i) it belongs to $M_j(\hat\rho)$. If $\hat\rho_j(x)=\bot$, then $x$ belongs to no
pair of $M_j(\hat\rho)$. Thus, the recorded partner of every agent is its partner
in $M_j(\hat\rho)$, and (iv) implies that $M_j(\hat\rho)$ is stable. By (iii), the
matchings $M_1(\hat\rho),\dots,M_c(\hat\rho)$ are pairwise edge-disjoint.
 
It remains to see that they are pairwise distinct. If $c=1$, this is immediate. If $c\ge2$, then $I$ has an acceptable pair, since otherwise
Step~\ref{step:noedge} would have answered no. Hence the empty matching is not stable, so every stable matching is
non-empty. Pairwise edge-disjoint non-empty matchings are pairwise distinct.
 
Conversely, let $M_1,\dots,M_c$ be pairwise distinct, pairwise edge-disjoint stable
matchings, and set $\hat\rho_j(x)=\nu_{M_j}(x)$. Since $D$ is faithful, these values
belong to $D(x)$. The resulting configuration is valid, and
$M_j(\hat\rho)=M_j$ for every $j$.
\end{proof}
 
\restatestmt{rstthmdp}{thm:dp}
 
\begin{proof}
We show that Algorithm~\ref{alg:dp} achieves this.

\emph{Correctness of Steps~\ref{step:noedge}--\ref{step:bound}.}
Step~\ref{step:noedge} is correct because an instance without acceptable pairs has
only the empty matching, which is stable, and a family of distinct matchings can
contain it only once. Thus, the answer is yes exactly when $c=1$.
Step~\ref{step:irving} is correct because $c\ge1$ matchings can exist only if at
least one stable matching exists. Step~\ref{step:bound} is reached only if $I$ has
an acceptable pair and admits a stable matching, so \Cref{lem:optbound} applies.
That lemma gives
$\OPT(I)\le\min\{\Delta(I),\tw(I)\}\le\min\{\Delta(I),w\}$, because the given
decomposition has width $w\ge\tw(I)$, and also
$\OPT(I)\le\min_{x\in S(I)}|\SP(x)|$. Hence, whenever Step~\ref{step:bound} answers
no, the instance has fewer than $c$ pairwise edge-disjoint stable matchings.
When $D=D_{\SP}$, the matched set $S(I)$ and the sets $\SP(x)$ are available from
the computation of $D$ (\Cref{lem:stablepairs}), so the second test of
Step~\ref{step:bound} takes time $O(n)$.
 
\emph{Correctness of Step~\ref{step:dp}.} By \Cref{lem:dptrans}, the set computed at
the root is the set of feasible profiles of the root, and by \Cref{lem:dproot} the
empty profile is feasible if and only if the required $c$ matchings exist.
 
\emph{Running time.} Steps~\ref{step:noedge} and~\ref{step:irving} take time
$O(n+m)$, where $m$ is the number of acceptable pairs, using the linear-time
implementation of Irving's algorithm for incomplete lists~\cite{Irving85,GusfieldIrving89}.
Since $G_I$ has treewidth at most $w$, it has at most $wn$ edges
(\Cref{lem:degtw}), so this is $O(wn)$ and is subsumed by the stated bound.
Step~\ref{step:bound} takes time $O(n)$. Step~\ref{step:nice} converts the
decomposition into a nice one of width $w$ with $O(wn)$ nodes, in time $O(w^3n)$.
For Step~\ref{step:dp}, note that a bag has at most $w+1$ vertices, so there are at most
$d^{\,c(w+1)}$ profiles at each node, each described by $c(w+1)$ values. A leaf,
an introduce-vertex node, and a join node are processed in time proportional to
the number of profiles at the node and its children, up to a factor
$(w+c)^{O(1)}$ for storing and looking up profiles. An introduce-edge node performs
$O(c)$ tests per profile, and a forget node is processed by projecting each feasible
profile of its child onto $X_t$, again in time
$d^{\,c(w+1)}\cdot(w+c)^{O(1)}$. Summing over the $O(wn)$ nodes gives the claimed
bound.
\end{proof}
 
\restatestmt{rstthmtw}{thm:tw}
 
\begin{proof}
For the first claim, apply \Cref{thm:dp} with the full domain assignment. Since
$d\le\Delta+1$ and this assignment is obtained directly from the preference lists,
the stated running time follows.
For the second bound, first compute a tree decomposition of width
$w\le2\tw+1$ in time $2^{O(\tw)}\cdot n$~\cite{Korhonen21}. That algorithm takes
a target width $k$ as input and either returns a tree decomposition of width at
most $2k+1$ or reports that $\tw>k$; running it for $k=0,1,2,\dots$ until it
succeeds takes time $2^{O(\tw)}\cdot n$ in total. The resulting decomposition has
$2^{O(\tw)}\cdot n$ nodes and can be converted into a tree decomposition of the
same width with $O(wn)$ nodes, as required by \Cref{thm:dp}, in time
$O(w^2)\cdot2^{O(\tw)}\cdot n=2^{O(\tw)}\cdot n$~\cite[Lemma~7.4]{CyganEtAl15}.
Substituting $w\le2\tw+1$ into the running-time bound of \Cref{thm:dp} gives
$(\Delta+1)^{c(2\tw+2)}\cdot(\tw+c)^{O(1)}\cdot n$.
Together with the time needed to compute the decomposition, this gives the
claimed running time.
\end{proof}
 
\restatestmt{rstthmsp}{thm:sp}
 
\begin{proof}
If $I$ has no acceptable pair or no stable matching, Steps~\ref{step:noedge}
and~\ref{step:irving} answer. Otherwise, compute the stable-partner assignment
$D_{\SP}$ by \Cref{lem:stablepairs}; since $G_I$ has treewidth at most $w$, it
has $m\le wn$ edges (\Cref{lem:degtw}), so this takes time
$O((n+m)^2)=O((w+1)^2n^2)$. Then apply \Cref{thm:dp}.
Here $d\le\max\{1,s\}$. No value $\bot$ is needed for agents in the matched set,
since they are matched in every stable matching.
\end{proof}
 
\restatestmt{rstcortw}{cor:tw}
 
\begin{proof}
In each case, as in the proof of \Cref{thm:tw}, we compute a tree decomposition
of width $w\le2\tw+1$ with $O(wn)$ nodes in time
$2^{O(\tw)}\cdot n$~\cite{Korhonen21,CyganEtAl15}. This gives the additive term
$2^{O(\tw)}\cdot n$ in every bound. We then run Algorithm~\ref{alg:dp}; after
Step~\ref{step:bound}, we may assume $c\le\min\{\Delta,w\}$, and with the
stable-partner assignment the second test of Step~\ref{step:bound} also ensures
$c\le\min_{x\in S(I)}|\SP(x)|\le s$.
 
For~\ref{it:twdelta}, substitute
$c\le\min\{\Delta,w\}\le\min\{\Delta,2\tw+1\}$ and
$w\le2\tw+1$ into \Cref{thm:tw}. For~\ref{it:tws}, substitute $c\le s$ and
$w\le2\tw+1$ into \Cref{thm:sp}; here $s\ge1$, since the matched set is non-empty
once $I$ has an acceptable pair and a stable matching. For~\ref{it:xp}, use
\Cref{thm:tw} with $\Delta+1\le n$ and $c\le w\le2\tw+1$. This gives
$n^{(2\tw+1)(2\tw+2)}\cdot n^{O(1)}=n^{O(\tw^2)}$ for the dynamic program.
For~\ref{it:xpc}, use \Cref{thm:tw} with $\Delta+1\le n$, which gives
$n^{c(2\tw+2)}\cdot(\tw+c)^{O(1)}\cdot n=n^{c(2\tw+2)+O(1)}$ for the dynamic
program.
\end{proof}

\section{Is treewidth alone enough?}\label{sec:twopen}

The dynamic program can be viewed as a binary constraint satisfaction problem whose
constraint graph is $G_I$ and whose variables take values in $D(x)^c$, corresponding
to the possible partner positions of each agent in the $c$ matchings. By
\Cref{thm:sp}, this gives a fixed-parameter tractable algorithm when the number of
stable partners is bounded as well. We next record a structural property of
edge-disjoint stable matchings that is relevant to the question of whether the
treewidth alone suffices.

\begin{lemma}\label{lem:cycles}
Let $I$ be an SRI instance with matched set $S$, and let $M$ and $M'$ be
edge-disjoint stable matchings of $I$. Then the graph with vertex set $S$ and edge
set $M\cup M'$ is a disjoint union of cycles, each of even length at least $4$,
whose edges alternate between $M$ and $M'$. Consequently, for every agent
$x\in S$, the partners $M(x)$ and $M'(x)$ lie in the same connected component of
$G_I-x$.
\end{lemma}

\begin{proof}
By \Cref{prop:rural}, both $M$ and $M'$ match exactly the agents of $S$. Thus every
edge of $M\cup M'$ has both endpoints in $S$. Every agent $x\in S$ is incident with
exactly one edge of $M$ and exactly one edge of $M'$, and these two edges are
different because $M$ and $M'$ are edge-disjoint. Hence every vertex of
$(S,M\cup M')$ has degree exactly $2$, so this graph is a disjoint union of cycles.

Along each cycle, the edges alternate between $M$ and $M'$, since consecutive edges
share a vertex and each of $M$ and $M'$ is a matching. Thus every cycle has even
length. Since the graph is simple, every cycle has length at least $3$, and hence
at least $4$.

For the last statement, let $C$ be the cycle containing $x$. Removing $x$ from $C$
leaves a path from $M(x)$ to $M'(x)$ that avoids $x$ and consists only of acceptable
pairs. Therefore, $M(x)$ and $M'(x)$ belong to the same connected component of
$G_I-x$.
\end{proof}

\begin{remark}[on W{[1]}-hardness parameterised by treewidth]\label{rem:csp}
We leave open whether, for fixed $c$, $c$-\MDS{SRI} is fixed-parameter tractable
parameterised by $\tw$ alone, in particular for $c=2$. By \Cref{cor:tw}, the problem is
in XP for this parameter. The natural unbounded-domain analogue, \textsc{List
Colouring}, is W[1]-hard parameterised by treewidth~\cite{FellowsEtAl11}, suggesting
that the answer might be negative. The results above nevertheless identify several
obstacles that a W[1]-hardness proof would have to overcome.

\begin{itemize}
  \item By \Cref{thm:sp}, hard instances must contain agents with an unbounded
        number of stable partners. Moreover, by \Cref{lem:optbound}, the number
        $c$ of matchings is at most the treewidth.
  \item By \Cref{lem:cycles}, the two partners of an agent $x$ in two
        edge-disjoint stable matchings cannot be chosen independently from
        different branches attached only at $x$. They are connected by an
        alternating path avoiding $x$, and every agent on this path must change
        its partner as well. This rules out the most natural selector gadget,
        in which a high-degree agent chooses a value by being matched into one
        of many private sub-gadgets. In \textsc{List Colouring}, by contrast, a
        vertex can choose its colour independently from its list, so the analogy
        is only partial.
  \item Within a single matching, an acceptable pair $\{x,y\}$ only forbids
        both agents from having partners below each other on their lists. Moreover, a single stable matching can be found
        in polynomial time~\cite{Irving85}. Thus, the non-monotone constraints
        needed for a W[1]-hardness reduction would have to arise from the
        disjointness condition between the matchings.
\end{itemize}

The same structural property also suggests a possible algorithmic approach. By
\Cref{lem:cycles}, the union of two edge-disjoint stable matchings is a collection
of alternating cycles, reminiscent of the connectivity structures handled by
dynamic programs over tree decompositions. The difficulty is that such an approach
would still need a way to compress the possible partner positions of a
high-degree agent. We do not currently know how to obtain such a compression.
\end{remark}

\end{document}